\documentclass[12pt]{article}
\usepackage[utf8]{inputenc}
\usepackage[
  backend=biber,
  bibstyle=vancouver,
  citestyle=numeric-comp,
  sorting=none,
  sortcites=true,
  doi=true,
  natbib=true
]{biblatex}
\usepackage{fullpage}
\usepackage{lineno}
\usepackage{xcolor}
\usepackage{pdflscape}
\usepackage{hyperref}
\usepackage{authblk}
\usepackage{amsmath,amssymb,graphicx,subcaption}
\usepackage{amsmath,amssymb,graphicx,hyperref}
\usepackage{graphicx}
\usepackage{tikz}
\usepackage{adjustbox}
\usepackage{floatpag}

\renewcommand{\vec}[1]{\boldsymbol{#1}}
\renewcommand{\d}[1]{\mathrm{d}#1}
\newcommand{\T}{\mathrm{T}}
\newcommand{\Figref}[1]{Figure \ref{#1}}
\renewcommand{\eqref}[1]{Equation (\ref{#1})}
\newcommand{\bchi}{\ensuremath{\boldsymbol{\chi}}}
\newcommand{\Eqref}[1]{Equation (\ref{#1})}
\newcommand{\Secref}[1]{Section \ref{#1}}
\newcommand{\secref}[1]{Section \ref{#1}}

\newcommand{\rsbreak}{} 
\usepackage{geometry}
\usepackage{float}

\title{\sc{Data-informed modelling with partial differential equations}}

\author[1,2]{Eamon Conway}
\author[1,2]{Matthew J. Simpson}
\affil[1]{School of Mathematical Sciences, Queensland University of Technology (QUT), Brisbane, Australia.}
\affil[2]{ARC Centre of Excellence for the Mathematical Analysis of Cellular Systems, QUT, Brisbane,  Australia.}
\date{}
\begin{document}

\maketitle

\begin{abstract}
Partial differential equation (PDE) models are widely used  to study processes in physics, chemistry, biology and engineering. 
A central challenge in applying PDE models is estimating unknown  model parameters from observed data. Conventional parameter 
estimation approaches, such as maximum likelihood estimation  and Markov chain Monte Carlo sampling, typically require repeated 
numerical solutions of the governing PDE at different parameter  values, which can be computationally prohibitive. Here, we develop 
a generalised profiling framework for estimating the parameters  and solutions of linear and nonlinear PDE models with observation 
models from the exponential family of distributions. Our approach  combines tensor-product B-splines, iteratively reweighted least 
squares and Gauss--Newton optimisation to incorporate the governing  PDE directly into the parameter estimation procedure. We demonstrate 
the framework using four practical PDE models with both additive Gaussian and non-Gaussian observation models, obtaining accurate 
parameter and solution estimates without explicitly solving the governing PDEs. The code required to reproduce all examples in 
this article is publicly available in a  \href{https://github.com/EamonConway/GeneralisedProfiling.jl}{GitHub} repository.
\end{abstract}

\rsbreak
\section{Introduction}
Mathematical models based on partial differential equations (PDEs) are routinely used to study a broad range of processes, including 
the pricing of derivatives~\cite{wilmott_mathematics_1995},  population dynamics~\cite{murray_mathematical_2002}, heat and mass 
transfer~\cite{stewart_transport_1962}, weather  prediction~\cite{melvin_mixed_2024} and spacetime 
dynamics~\cite{misner_gravitation_2017}. To use PDE models to interpret experimental observations and make predictions, unknown 
model parameters, such as diffusivities, advection velocities  and reaction rates, must often be estimated from data. Parameter 
estimation is therefore central to the practical application of PDE models across science and engineering.

Parameter estimation typically involves specifying a  {\it process model} and an {\it observation model} 
~\cite{murphy_implementing_2024}. Here, the process model is a  deterministic PDE whose solution, $h(x,t)$, describes a quantity 
of interest, such as the spatiotemporal distribution of temperature  in a conductor. The observation model provides a probabilistic 
description of the relationship between the process model solution  and experimental observations. A common choice is an 
{\it additive Gaussian noise model}, where observations are  treated as samples from $d \sim \mathcal{N}(h(x,t),\sigma^2)$, 
and the constant variance $\sigma^2$ is either specified or  estimated alongside the process model parameters. Together, the 
process and observation models define a likelihood function that  forms the basis of many parameter estimation approaches, including 
maximum likelihood estimation~\cite{wasserman_all_2004,pawitan_all_2001} and  Bayesian inference using Markov chain Monte Carlo 
methods~\cite{brooks_handbook_2011,hastings_monte_1970, siekmann_mcmc_2012,hoffman_no-u-turn_2014}. Conventional 
implementations of these approaches require repeated solutions  of the process model at different candidate parameter values. 
Despite the availability of powerful numerical methods for  solving PDEs~\cite{zill_differential_nodate,bueler_petsc_2020}, 
repeatedly computing PDE solutions within a parameter estimation  algorithm can be computationally demanding.

Generalised profiling~\cite{cao_parameter_2007,cao_estimating_2008,ramsay_dynamic_2017,heckman_penalized_2000,simpson_penalized_2026,
xin_qi_asymptotic_2010,xun_parameter_2013,ramsay_parameter_2007,frasso_parameter_2016} is a statistical framework for parameter 
estimation that avoids repeatedly solving the process model. Originally developed for ordinary differential equation (ODE) 
models, generalised profiling simultaneously estimates unknown model parameters and approximates the model solution using a 
basis expansion, balancing agreement with observed data and  satisfaction of the governing differential equations. Previous 
applications have predominantly focused on ODE-based process  models with additive Gaussian observation models. 
While the assumption of additive Gaussian noise is appropriate for many applications, the choice of observation noise model should be informed by the underlying process \cite{breto_time_2009}.
For example, mathematical models in  biology often describe the evolution of continuous cell densities, 
whereas experimental observations involve discrete cell  counts~\cite{simpson_modelling_2024,simpson_inference_2025,}. 
Similarly, epidemiologists estimate disease transmission parameters from integer observed case counts \cite{wheeler_informing_2024,abbott_estimating_2020,golding_modelling_2023}. Even when the process model 
accurately describes the underlying dynamics, an inappropriate  observation model can compromise parameter estimation and 
prediction~\cite{murphy_implementing_2024}. 
Recent work has  extended generalised profiling to accommodate Poisson and 
Bernoulli observation models~\cite{nanshan_dynamical_2022}.  Motivated by the success of {\it generalised linear models} in 
statistics, we consider observation models from the  {\it exponential family} of distributions~\cite{nelder_generalized_1972,
green_iteratively_1984,dunn_generalized_2018}.

In this work, we develop a generalised profiling framework for  estimating the parameters and solutions of linear and nonlinear 
PDE models with observation models from the exponential family  of distributions. We first introduce tensor-product B-splines 
for multivariate function approximation, exploiting their compact support and efficient differentiation to facilitate sparse matrix 
computations~\cite{de_boor_practical_1978}. We develop our framework  through four classical PDE models with observation models of 
increasing complexity: linear advection and reaction--diffusion  with additive Gaussian noise, linear reaction--diffusion with lognormal 
noise, and the nonlinear Fisher--KPP equation with binomial noise.  These examples motivate the development of an algorithm 
that combines iteratively reweighted least squares  (IRLS)~\cite{nelder_generalized_1972,green_iteratively_1984} with 
Gauss--Newton optimisation~\cite{bonnans_numerical_2006,antoniou_practical_2021} to accommodate nonlinearities arising 
from both the process and observation models. Our results  demonstrate how the governing structure of PDE models can be 
incorporated directly into parameter and solution estimation, providing an alternative to conventional approaches that rely 
on repeated numerical solutions of PDEs.

\section{Function approximation with B-splines}

\subsection{Univariate B-splines} \label{sec:univariate_splines}

Splines of order $p+1$ are piecewise polynomials of degree $p$ defined over intervals determined by a non-decreasing sequence of {\it knots}, with prescribed smoothness at the knots~\cite{de_boor_practical_1978}. For a given polynomial degree and knot sequence, splines form a finite-dimensional vector space that can be represented using B-spline basis functions.

Given a knot vector $\vec{\kappa}=[\kappa_1,\ldots,\kappa_K]^\T$, B-spline basis functions of order $1$ are defined by
\begin{equation}
    B_{k,0}(x)=
    \begin{cases}
        1, & \kappa_k\leq x<\kappa_{k+1},\\
        0, & \textrm{otherwise}.
    \end{cases}
    \nonumber
\end{equation}
Higher-order basis functions are defined using the Cox--de Boor recursion formula
\cite{cox_numerical_1972,de_boor_calculating_1972,
de_boor_practical_1978},
\begin{equation}
\label{eq:CoxDeBoor}
B_{k,p}(x)= \left(
\frac{x-\kappa_k}{\kappa_{k+p}-\kappa_k}\right)B_{k,p-1}(x)
+
\left(\frac{\kappa_{k+p+1}-x}{\kappa_{k+p+1}-\kappa_{k+1}}\right)
B_{k+1,p-1}(x),
\end{equation}
where terms with zero denominators are defined to be zero.  This complication arises when knot locations are repeated. The polynomial degree and knot multiplicities determine the 
smoothness of the spline. At an interior knot of multiplicity $m$, a spline of order $p+1$ has continuous derivatives up to  order $p-m$, for $1\leq m\leq p$.

Given the B-spline basis $\mathcal{B}_{p+1}=\{\phi_i\}_{i=1}^{I}$, where  $\phi_i(x)=B_{i,p}(x)$, a univariate spline is expressed as
\begin{equation}
\label{eq:BSplineBasis}
f(x)=\sum_{i=1}^{I}f_i\phi_i(x),
\end{equation}
where $f_i$ are unknown coefficients. An attractive feature of this representation is that both the spline and its 
derivatives can be evaluated efficiently. Throughout this  work we use the Julia package \texttt{BSplineKit.jl} 
\cite{polanco_bsplinekitjl_2021,bezanson_julia_2017}  to evaluate B-spline basis functions and their derivatives.

\subsection{Tensor-product B-splines} \label{sec:tensor_spline}

To approximate solutions of PDE models, we extend the univariate construction to functions of multiple independent 
variables. Here we consider functions of position, $x$, and time, $t$, noting that our construction extends naturally 
to higher dimensions, but that the focus of this work is to work with PDE-based process models where the solutions involve two independent variables.

We introduce a second univariate B-spline basis  $\mathcal{T}_{q+1}=\{\psi_j\}_{j=1}^{J}$ of order $q+1$, 
defined using the knot vector  $\vec{\tau}=[\tau_1,\ldots,\tau_M]^\T$.  A tensor-product spline is expressed as
\begin{equation}
\label{eq:tensor_spline}
h(x,t)=\sum_{i=1}^{I}\sum_{j=1}^{J}
h_{ij}\phi_i(x)\psi_j(t),
\end{equation}
where $h_{ij}$ are unknown coefficients and  $\chi_{i,j}(x,t)=\phi_i(x)\psi_j(t)$ defines the $IJ$ 
tensor-product basis functions~\cite{de_boor_practical_1978,axler_linear_1997}.

Tensor-product basis functions retain the compact support  of univariate B-splines, and partial derivatives are evaluated by differentiating the corresponding univariate  basis functions,
\begin{equation}
\frac{\partial^{m+n} h(x,t)}{\partial x^m\partial t^n}
=
\sum_{i=1}^{I}\sum_{j=1}^{J}
h_{ij}\phi_i^{(m)}(x)\psi_j^{(n)}(t).
\nonumber
\end{equation}
Consequently, the same set of coefficients determines both  the spline and its partial derivatives.

\subsection{Approximating noisy observations}

To illustrate how we may approximate noisy observations using  tensor-product B-splines, consider a travelling Gaussian profile,
\begin{equation}
\label{eq:travelling_wave}
h(x,t)=a+b\exp\left(
-\frac{(x-vt-x_0)^2}{c^2}
\right),
\end{equation}
which propagates in the positive $x$-direction at speed $v$ without changing shape, and the parameters $a$, $b$, $c$  and $x_0$ control shape and location of the wave, respectively.  For our purposes it is useful to note that \eqref{eq:travelling_wave} is a solution of the linear advection equation~\cite{haberman_applied_2013},
\begin{equation}
\label{eq:linear_advection_pde}
\frac{\partial h}{\partial t}
=-v\frac{\partial h}{\partial x}.
\end{equation}

We generate noisy observations at $N$ space-time locations, $x_n\in[-1,1]$ and $t_n\in[0,1]$, by assuming that measurements are corrupted with additive Gaussian noise, namely,
\begin{equation}
d_n=h(x_n,t_n)+\sigma\varepsilon_n,
\qquad
\varepsilon_n\sim\mathcal{N}(0,1),
\nonumber
\end{equation}
where $\sigma>0$ controls the magnitude of the observation noise.

Collecting the observations into a vector $\vec{d}=[d_1,\ldots,d_N]^\T$ and the spline coefficients 
into a vector  $\vec{h}=[h_{1,1},\ldots,h_{1,J},h_{2,1},\ldots,h_{I,J}]^\T$,
we obtain the linear observation model
\begin{equation}
\label{eq:BSplineData}
\vec{d}=\boldsymbol{X}\vec{h}+\sigma\vec{\varepsilon},
\end{equation}
where $\boldsymbol{X}$ is an $N\times IJ$ design matrix with 
entries
\[
X_{n,(i-1)J+j}=\chi_{i,j}(x_n,t_n).
\]
For $IJ\leq N$, we estimate the spline coefficients by solving the linear least-squares problem
\begin{equation}
\label{eq:BSplineLS}
\vec{h}^*=\underset{\vec{h}}{\operatorname{argmin}}
\left\| \, \vec{d}-\boldsymbol{X}\vec{h} \, \right\|^2,
\end{equation}
using Julia's backslash operator 
\cite{bezanson_julia_2017}.

\begin{figure}
    \centering
    \includegraphics[width=\linewidth]
    {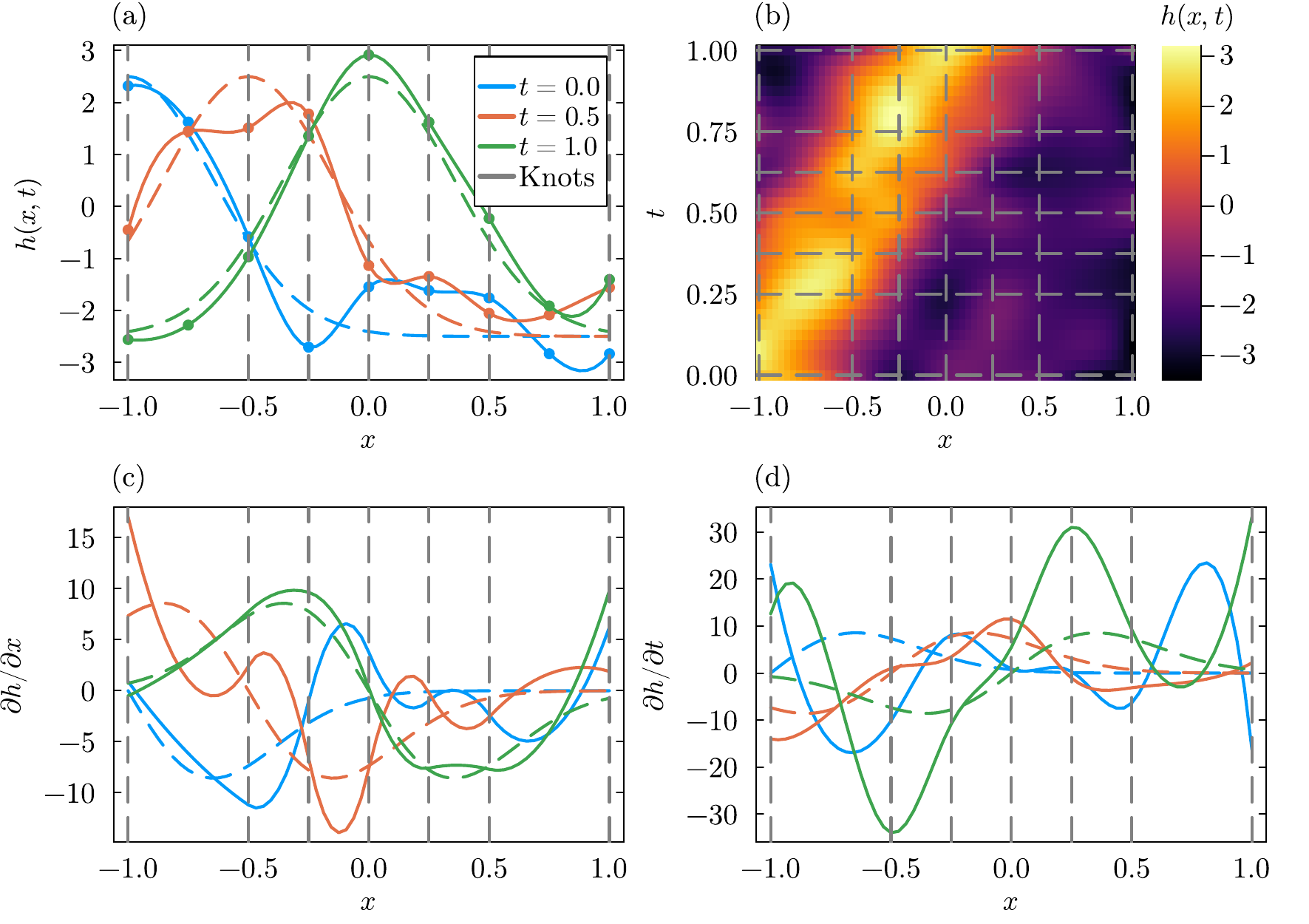}
    \linespread{0.9}\selectfont
    \caption{
    Tensor-product B-spline approximation of a noisy travelling 
    Gaussian profile with $a=-2.5$, $b=5$, $c=0.5$, $x_0=-1$, $v=1$ 
    and $\sigma=0.5$.
    (a) Fitted spline (solid), observations (circles) and 
    exact solution (dashed) at three times.
    (b) Surface plot of the fitted spline.
    (c)--(d) Spatial and temporal derivatives of the fitted 
    spline (solid) and exact solution (dashed), respectively.
    Grey dashed lines indicate knot locations.}
    \label{fig:simple_interpolant}
\end{figure}

\Figref{fig:simple_interpolant} illustrates the tensor-product 
spline approximation obtained by solving \eqref{eq:BSplineLS}
using cubic B-splines in both space and time. The knot 
locations are indicated in grey. 
The spline approximation reproduces the observations exactly, including the observation noise (\Figref{fig:simple_interpolant}(a)--(b)).  
In this sense the splines match the noise rather than the underlying signal.
This means that the spatial and temporal derivatives of the spline differ substantially from those of the underlying function used to generate the noisy data (\Figref{fig:simple_interpolant}(c)--(d)).

This straightforward but illustrative example highlights that accurately fitting observations  does not necessarily lead to accurate estimates of the derivatives appearing in a PDE model.
In \secref{sec:results_linear_advection_pde}, we revisit this 
example, incorporating the governing PDE into the spline approximation procedure allowing us to estimate both the underlying function 
and unknown PDE parameters.

\section{Generalised profiling}
\label{sec:generalised_profiling}

Generalised profiling is an iterative algorithm that uses observed data, $\vec d$, to approximate the solution of a differential equation and estimate unknown 
parameters, $\boldsymbol{\theta}$. Here, we approximate the solution of a PDE, $h(x,t)$, using a tensor-product spline, as in \Eqref{eq:tensor_spline}, 
and $\boldsymbol{\theta}$ contains one or more unknown PDE parameters.
Generalised profiling involves minimising a penalised objective function,
\begin{equation}
\label{eq:penalised_likelihood}
\ell(\vec h, \boldsymbol{\theta}| \vec d) = w_\textrm{d} \ell_\textrm{d}(\vec h | \vec d) + w_\textrm{m} \ell_\textrm{m}(\vec h, \boldsymbol{\theta}),
\end{equation}
where $\ell_\textrm{d}(\vec h|\vec d)$ measures the discrepancy between the spline 
and the observed data, $\ell_\textrm{m}(\vec h, \boldsymbol{\theta})$ measures the 
discrepancy between the spline and the PDE model, and $w_\textrm{d}>0$ and 
$w_\textrm{m}>0$ are weights that are used to balance the degree to which the estimated spline matches the data while also approximately enforcing the PDE~\cite{simpson_penalized_2026}.
The aim is to estimate the model parameters, $\boldsymbol{\theta}^{*}$, and spline 
coefficients, $\vec h^{*}$, by minimising \Eqref{eq:penalised_likelihood}.

We initialise the algorithm by solving,
$$
\vec h^{*(0)} = \underset{\vec h}{\operatorname{argmin}} \;\left(\ell_\textrm{d}(\vec h|\vec d) + \lambda \|\vec h\|^2\right),
$$
where $\lambda \|\vec h\|^2$ is a Tikhonov regularisation term that penalises 
the initial spline coefficients towards zero~\cite{tikhonov_numerical_1995}.
We then alternate between updating the parameter estimates,
$$
\boldsymbol{\theta}^{*(i+1)} = \underset{\boldsymbol{\theta}}{\operatorname{argmin}} \;\ell(\vec h^{*(i)}, \boldsymbol{\theta}),
$$
and updating the spline coefficients,
$$
\vec h^{*(i+1)} = \underset{\vec h}{\operatorname{argmin}} \;\ell(\vec h, \boldsymbol{\theta}^{*(i+1)}).
$$
At each iteration, we update the weights $w_\textrm{d}$ and $w_\textrm{m}$  to account for the relative magnitudes of the data-matching and 
model-matching objective functions, respectively. Following~\cite{simpson_penalized_2026}, 
we update the weights according to
\begin{equation}
    w_\textrm{d}^{(i+1)} = \frac{1}{\ell_\textrm{d}(\mathbf{h}^{*(i)}|\mathbf{d})},
    \qquad
    w_\textrm{m}^{(i+1)} = \frac{1}{\ell_\textrm{m}(\mathbf{h}^{*(i)},
    \boldsymbol{\theta}^{*(i+1)})}.
\end{equation}
This approach allows us to adaptively balance data matching and model matching without prescribing fixed weights in advance. 
We repeatedly update the parameter estimates, weights and spline coefficients until convergence. Depending on the PDE model and 
the observation noise model, updating the parameter estimates  and spline coefficients involves solving a sequence of computationally inexpensive linear or nonlinear least-squares problems.

Generalised profiling has been successfully applied to ODE models~\cite{ramsay_dynamic_2017,simpson_penalized_2026} and linear PDE models~\cite{xun_parameter_2013,frasso_parameter_2016}, 
with previous applications largely focusing on additive Gaussian observation noise. Here, we consider four classical PDE models of increasing complexity to demonstrate 
how generalised profiling can be applied to linear and nonlinear PDE models  with Gaussian and non-Gaussian observation noise models.

\subsection{Linear advection with additive Gaussian noise} \label{sec:results_linear_advection_pde}

As a first example, we revisit the data in \Secref{sec:tensor_spline} to estimate the unknown velocity, $v$, in the linear advection equation, 
\Eqref{eq:linear_advection_pde}. Assuming additive Gaussian observation noise, an appropriate data-matching objective function is,
\begin{equation}
\ell_\textrm{d}(\vec h) = \| \, \vec d- \boldsymbol X \vec h \,\|^2.
\label{eq:gaussian_tensor_spline_ls}
\end{equation}
Here we note that the maximising the log-likelihood function associated with an additive Gaussian observation model is mathematically equivalent to solving a least-squares objective function~\cite{simpson_parameter_2026,wasserman_all_2004}.   To construct the model-matching objective function, we define the pointwise PDE residual,
\begin{equation}
    \xi(h,x,t;v) = \frac{\partial h}{\partial t} + v\frac{\partial h}{\partial x},\nonumber
\end{equation}
which vanishes when $h(x,t)$ satisfies \Eqref{eq:linear_advection_pde}. Expressing $h(x,t)$ as a tensor-product spline gives,
\begin{equation}
\xi(\vec h,v,x,t) = \frac{\partial \bchi(x,t)^\T}{\partial t} \vec h + v \frac{\partial \bchi(x,t)^\T}{\partial x} \vec h,
\label{eq:linear_advection_discrepancy}
\end{equation}
where $\boldsymbol{\chi}(x,t) = [\chi_{1,1}(x,t),\chi_{1,2}(x,t),\allowbreak \ldots, \chi_{1,J}(x,t), \chi_{2,1}(x,t),\ldots, \chi_{I,J}(x,t)]^\T$ 
contains the $IJ$ tensor-product basis functions. Integrating the squared residual over the observation domain gives the 
model-matching objective function,
\begin{equation}
    \ell_\textrm{m}(\vec h, v) =  \int_{0}^1 \int_{-1}^1 \xi(\vec h, v, x,t)^2 \; \d x \;\d t.
    \label{eq:lm_linear_advection}
\end{equation}
Note that $\ell_\textrm{m}(\vec h,v)=0$ if the spline satisfies the PDE 
throughout the domain.

We evaluate \Eqref{eq:lm_linear_advection} using Gauss-Legendre quadrature, which integrates polynomials of degree up to $2M-1$ 
exactly using $M$ quadrature points~\cite{bradie_friendly_2006}. Since the tensor-product spline is constructed from piecewise 
polynomials of degrees $p$ and $q$, we apply quadrature separately over each knot rectangle, giving,
\begin{equation}
    \ell_\textrm{m} = \sum_{g=1}^G \omega_g \xi(\vec h, v, \alpha_g,\beta_g)^2,
    \label{eq:lm_linear_advection_gauss}
\end{equation}
where $(\alpha_g,\beta_g)$ and $\omega_g$ are the quadrature points  and corresponding weights, respectively, and $G$ is the total 
number of quadrature points. With sufficiently many quadrature points in each knot rectangle, 
\Eqref{eq:lm_linear_advection_gauss} evaluates  \Eqref{eq:lm_linear_advection} exactly.

To express \Eqref{eq:lm_linear_advection_gauss} in matrix form, 
we define the diagonal matrix  $\boldsymbol Q = \operatorname{diag}([\omega_1,\omega_2,\ldots,\omega_G]^\T)$ 
of size $G\times G$, and the vectors  $\boldsymbol \alpha = [\alpha_1,\alpha_2,\ldots,\alpha_G]^\T$ and 
$\boldsymbol \beta = [\beta_1,\beta_2,\ldots,\beta_G]^\T$ containing 
the quadrature points. We also define the derivative matrices,
\begin{equation}
    \boldsymbol X_t = \left(\frac{\partial \bchi(\boldsymbol \alpha,\boldsymbol \beta)}{\partial t}\right)^\T,
    \qquad
    \boldsymbol X_x = \left(\frac{\partial \bchi(\boldsymbol \alpha,\boldsymbol \beta)}{\partial x}\right)^\T,
\end{equation}
both of size $G\times IJ$, containing the time and space derivatives  of the basis functions evaluated at the quadrature points, respectively.
The model-matching objective function can then be expressed as,
\begin{equation}
    \ell_\textrm{m}(\vec h,v) = \left\|\; \boldsymbol Q^{1/2} \left(\boldsymbol X_t + v \boldsymbol X_x\right)\vec h\;\right\|^2.
    \label{eq:linear_advection_ls}
\end{equation}
Combining \Eqref{eq:gaussian_tensor_spline_ls} and \Eqref{eq:linear_advection_ls} gives the penalised objective function,
\begin{equation}
\label{eq:least_square_linearadvection}
    \ell(\vec h, v) = w_\textrm{d}\|\,\vec d - \boldsymbol X \vec h \,\|^2 + w_\textrm{m} \left\|\, \boldsymbol Q^{1/2} \left(\boldsymbol X_t + v \boldsymbol X_x\right)\vec h\,\right\|^2.
\end{equation}

Using the initial spline estimate from \Secref{sec:tensor_spline} 
as $\vec h^{*(0)}$, we update the estimate for $v$ by solving,
$$
v^{*(i+1)} = \underset{v}{\operatorname{argmin}} \;\ell(\vec h^{*(i)}, v) = \underset{v}{\operatorname{argmin}} \left\|\, \boldsymbol Q^{1/2} \left(\boldsymbol X_t + v \boldsymbol X_x\right)\vec h^{*(i)}\,\right\|^2,
$$
which is quadratic in $v$ and can be minimised by solving the following overdetermined linear system
\begin{equation}
    \begin{bmatrix}
        \boldsymbol Q^{1/2}\boldsymbol X_x \vec h^{*(i)}
    \end{bmatrix}
    v^{*(i+1)} = 
    \begin{bmatrix}
        -\boldsymbol Q^{1/2}\boldsymbol X_t \vec h^{*(i)}
    \end{bmatrix},
    \label{eq:linear_advection_v_final}
\end{equation}
where the coefficient matrix is of size $G \times 1$.
We then update the spline coefficients by solving,
\begin{equation}
\vec h^{*(i+1)} = \underset{\vec h}{\operatorname{argmin}}\left(
  w_\textrm{d}\|\,\vec d - \boldsymbol X \vec h \,\|^2 + w_\textrm{m} \left\|\, \boldsymbol Q^{1/2} \left(\boldsymbol X_t + v^{*(i+1)} \boldsymbol X_x\right)\vec h\,\right\|^2\right).
  \label{eq:least_square_linearadvection_H_solve}
\end{equation}
Since \Eqref{eq:least_square_linearadvection_H_solve} is a weighted 
linear least-squares problem, we update the spline coefficients by 
solving a stacked linear system,
\begin{equation}
    \begin{bmatrix}
        \sqrt{w_\textrm{d}} \boldsymbol X \\[4pt]
        \sqrt{w_\textrm{m}} \boldsymbol Q^{1/2}\left(\boldsymbol X_t + v^{*(i+1)} \boldsymbol X_x\right)
    \end{bmatrix}
    \vec h^{*(i+1)}= 
    \begin{bmatrix}
        \sqrt{w_\textrm{d}} \vec d \\[4pt]
        \vec 0_G
    \end{bmatrix},
    \label{eq:linear_advection_h_final}
\end{equation}
where $\vec 0_G$ is a vector of $G$ zeros and the stacked coefficient matrix is of size $(N+G)\times IJ$, where $N$ is the number of observations, $G$ is the number of 
quadrature points and $IJ$ is the number of spline coefficients.  We alternate between solving \Eqref{eq:linear_advection_v_final} and \Eqref{eq:linear_advection_h_final} while updating the weights until convergence.
Importantly, estimating both the unknown PDE parameter and the spline coefficients requires only the repeated solution of two linear 
least-squares problems, without solving the PDE.

\begin{figure}[p]
    \thisfloatpagestyle{empty}
    \centering
    \rule{0pt}{0.99\textheight}%
    \begin{tikzpicture}[remember picture,overlay]
        \node[inner sep=0pt] at (current page.center) {%
            \begin{adjustbox}{max totalheight=0.96\paperheight}
                \begin{minipage}{0.9\paperwidth}
                    \centering
                    \includegraphics[width=\linewidth]{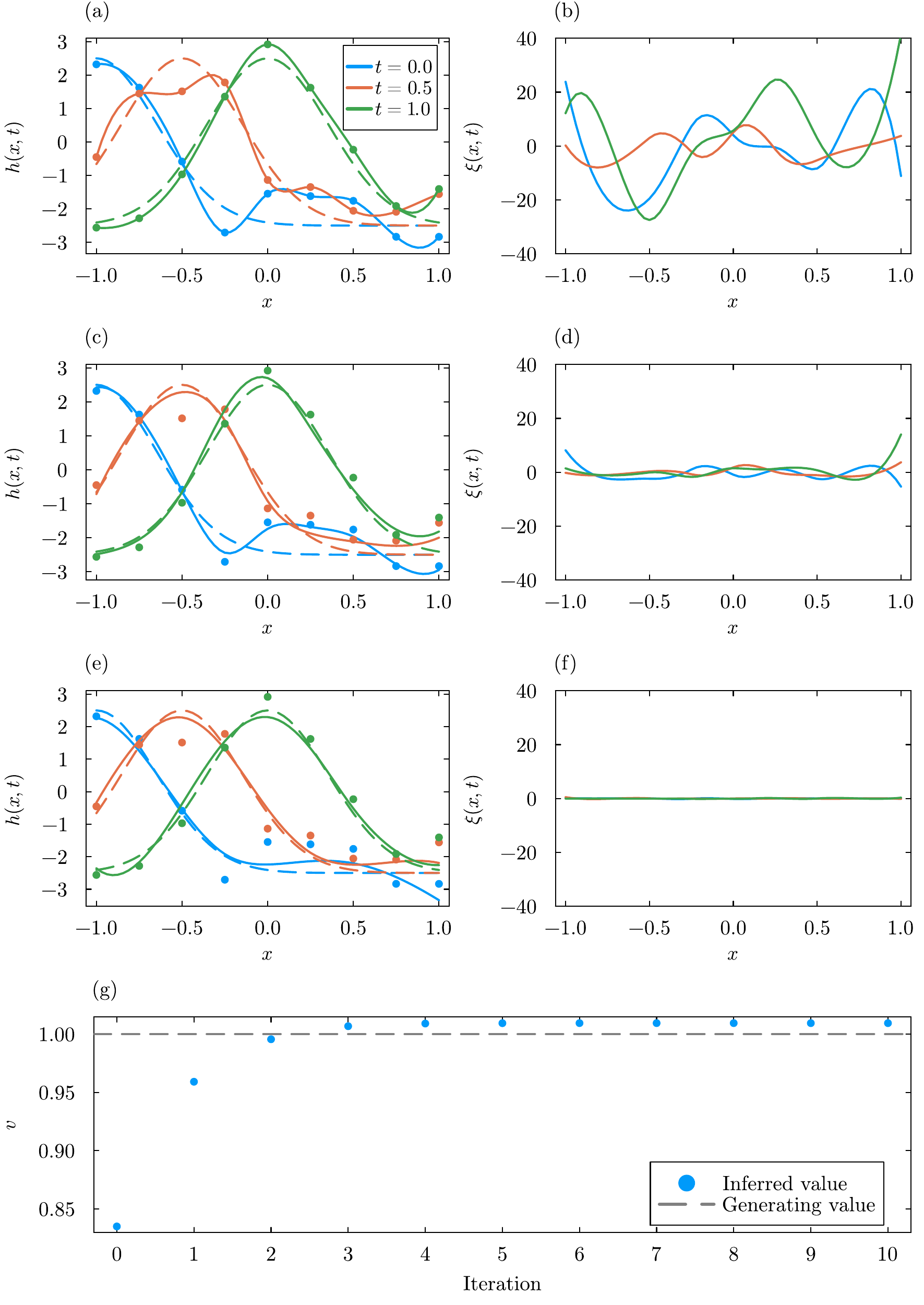}
    \caption{Generalised profiling for the linear advection equation 
    with additive Gaussian noise.
    Circles denote observations, dashed lines denote the exact solution 
    and solid lines denote the spline approximation.
    Spline approximations and corresponding PDE residuals are shown 
    at iterations zero (a)--(b), one (c)--(d) and five (e)--(f).
    (g) Convergence of the velocity estimate towards the known value.}
    \label{fig:gaussian_advection}
                \end{minipage}
            \end{adjustbox}
        };
    \end{tikzpicture}
\end{figure}

\Figref{fig:gaussian_advection} illustrates the convergence of generalised profiling for the linear advection equation.
The initial spline approximation closely fits the observed data but poorly satisfies the PDE model 
(\Figref{fig:gaussian_advection}(a)--(b)). After a single iteration, the spline provides a better approximation 
to the exact solution, the PDE residual is substantially reduced, and the velocity estimate moves towards the value used to generate the noisy data 
(\Figref{fig:gaussian_advection}(c)--(d),(g)). After five iterations, the parameter estimate appears to have converged and 
the spline closely approximates the exact solution 
(\Figref{fig:gaussian_advection}(e)--(g)).
Importantly, we obtain an accurate parameter estimate without 
solving the PDE model. Whilst we focus on point estimates, parameter and predictive 
uncertainty can also be quantified within the generalised profiling 
framework~\cite{simpson_quantifying_2026}.

\subsection{Linear reaction-diffusion equation with additive Gaussian noise}
\label{sec:LinearReactionDiffusion}

We now extend the approach in \Secref{sec:results_linear_advection_pde} to estimate two unknown parameters in the linear reaction-diffusion 
equation,
\begin{equation}
    \frac{\partial h}{\partial t} = D\frac{\partial^2 h}{\partial x^2}+rh,
    \label{eq:linear_reaction_diffusion}
\end{equation}
where $D>0$ is the diffusion coefficient, $r$ is the reaction rate, and our aim is to estimate the parameter  vector $\boldsymbol{\theta} = [D,r]^\T$. We consider \Eqref{eq:linear_reaction_diffusion} on $-\infty < x < \infty$ with a Gaussian-shaped initial condition,
\begin{equation}
    h(x,0) =
    \frac{A}{l} \exp\left(-\frac{x^2}{l^2}\right).
\end{equation}
This initial condition has amplitude $A/l$ and characteristic width $l$. While the exact solution of \Eqref{eq:linear_reaction_diffusion} with our choice of $h(x,0)$ can be obtained using integral transforms~\cite{zill_differential_nodate}, we do not report this solution here since it is not required for generalised profiling.  We do, however, use the exact solution to generate $N$ noisy observations,
\begin{equation}
    \vec d = h(\vec x,\vec t) + \sigma \boldsymbol\varepsilon,
    \label{eq:data_linear_reaction}
\end{equation}
where $\vec x$ and $\vec t$ are vectors of size $N$ containing the space-time locations of the data points, the elements of $\boldsymbol\varepsilon$ are independent standard Gaussian random variables and $\sigma$ is the standard 
deviation of the observation noise. The data-matching objective function is again given by 
\Eqref{eq:gaussian_tensor_spline_ls}.

The pointwise PDE residual is,
\begin{equation}
\xi(\vec h, \boldsymbol{\theta},x,t) = \frac{\partial \bchi(x,t)^\T}{\partial t} \vec h - D \frac{\partial^2 \bchi(x,t)^\T}{\partial x^2} \vec h - r\bchi(x,t)^\T \vec h,
\label{eq:linear_reaction_diffusion_pointwise}
\end{equation}
and we follow the approach in \Secref{sec:results_linear_advection_pde} 
to integrate the squared residual over the observation domain, 
$-1.5\leq x \leq 1.5$ and $0 \leq t \leq 1$.
In addition to the derivative matrix $\boldsymbol X_t$, we define,
\begin{equation}
    \boldsymbol X_{xx} = \left(\frac{\partial^2 \bchi(\boldsymbol \alpha,\boldsymbol \beta)}{\partial x^2}\right)^\T,
    \qquad
    \boldsymbol X_0 = \bchi(\boldsymbol \alpha,\boldsymbol \beta)^\T,
\end{equation}
both of size $G\times IJ$, containing the second spatial derivatives 
and values of the basis functions evaluated at the quadrature 
points, respectively.
Note that the quadrature points, weights and associated matrices 
are constructed separately for each example since the observation 
domains and knot locations may differ.
The model-matching objective function is,
\begin{equation}
\ell_\textrm{m}(\vec h, \boldsymbol{\theta}) = 
    \left\|\; \boldsymbol Q^{1/2} \left(\boldsymbol X_t - D \boldsymbol X_{xx} - r \boldsymbol X_0\right)\vec h\;\right\|^2,
\label{eq:lm_linear_reaction_diffusion}
\end{equation}
giving the penalised objective function,
\begin{equation}
\label{eq:reaction_diffusion_leastsquares}
    \ell(\vec h, \boldsymbol{\theta}) = w_\textrm{d}\|\;\vec d - \boldsymbol X \vec h \;\|^2 + w_\textrm{m} \left\|\; \boldsymbol Q^{1/2} \left(\boldsymbol X_t - D \boldsymbol X_{xx} - r \boldsymbol X_0\right)\vec h\;\right\|^2.
\end{equation}

Following the procedure in \Secref{sec:generalised_profiling}, we alternate between updating the parameter vector and spline coefficients.
The parameter vector is updated by solving,
\begin{equation}
\boldsymbol{\theta}^{*(i+1)} = \underset{\boldsymbol{\theta}}{\operatorname{argmin}} \left\|\; \boldsymbol Q^{1/2} \left(\boldsymbol X_t - D \boldsymbol X_{xx} - r \boldsymbol X_0\right)\vec h^{*(i)}\;\right\|^2,
\label{eq:Dr_iteration}
\end{equation}
which is quadratic in $\boldsymbol{\theta}$ and can be minimised by solving the following overdetermined linear system,
\begin{equation}
    \boldsymbol Q^{1/2}
    \begin{bmatrix}
        \boldsymbol X_{xx}\vec h^{*(i)} & \boldsymbol X_0\vec h^{*(i)}
    \end{bmatrix}
    \boldsymbol{\theta}^{*(i+1)} =
    \boldsymbol Q^{1/2}\boldsymbol X_t\vec h^{*(i)}.
    \label{eq:linear_reaction_diffusion_parameters}
\end{equation}
The coefficient matrix is of size $G\times 2$, and the 
least-squares solution is unique provided the matrix has full 
column rank.
Following the derivation in \Secref{sec:results_linear_advection_pde}, 
we update the spline coefficients using the updated parameter 
vector and solving the stacked linear system,
\begin{equation}
    \begin{bmatrix}
        \sqrt{w_\textrm{d}} \boldsymbol X \\[4pt]
        \sqrt{w_\textrm{m}} \boldsymbol Q^{1/2} \left(\boldsymbol X_t - D^{*(i+1)} \boldsymbol X_{xx} - r^{*(i+1)} \boldsymbol X_0\right)
    \end{bmatrix}
    \vec h^{*(i+1)} = 
    \begin{bmatrix}
        \sqrt{w_\textrm{d}} \vec d \\[4pt]
        \vec 0_G
    \end{bmatrix}.
    \label{eq:linear_reaction_diffusion_spline}
\end{equation}
As in \Eqref{eq:linear_advection_h_final}, the stacked coefficient 
matrix is of size $(N+G)\times IJ$.
We alternate between solving 
\Eqref{eq:linear_reaction_diffusion_parameters} and 
\Eqref{eq:linear_reaction_diffusion_spline} until convergence.

These first two examples illustrate an important feature of 
generalised profiling with additive Gaussian observation noise.
For PDEs that are linear in the dependent variable, updating the 
spline coefficients involves solving a linear least-squares problem.
Similarly, for PDEs that are linear in the unknown parameter vector, 
$\boldsymbol{\theta}$, updating the parameter estimates also 
involves solving a linear least-squares problem.

\begin{figure}[p]
    \thisfloatpagestyle{empty}
    \centering
    \rule{0pt}{0.99\textheight}%
    \begin{tikzpicture}[remember picture,overlay]
        \node[inner sep=0pt] at (current page.center) {%
            \begin{adjustbox}{max totalheight=0.96\paperheight}
                \begin{minipage}{0.9\paperwidth}
                    \centering
                   \includegraphics[width=\textwidth]{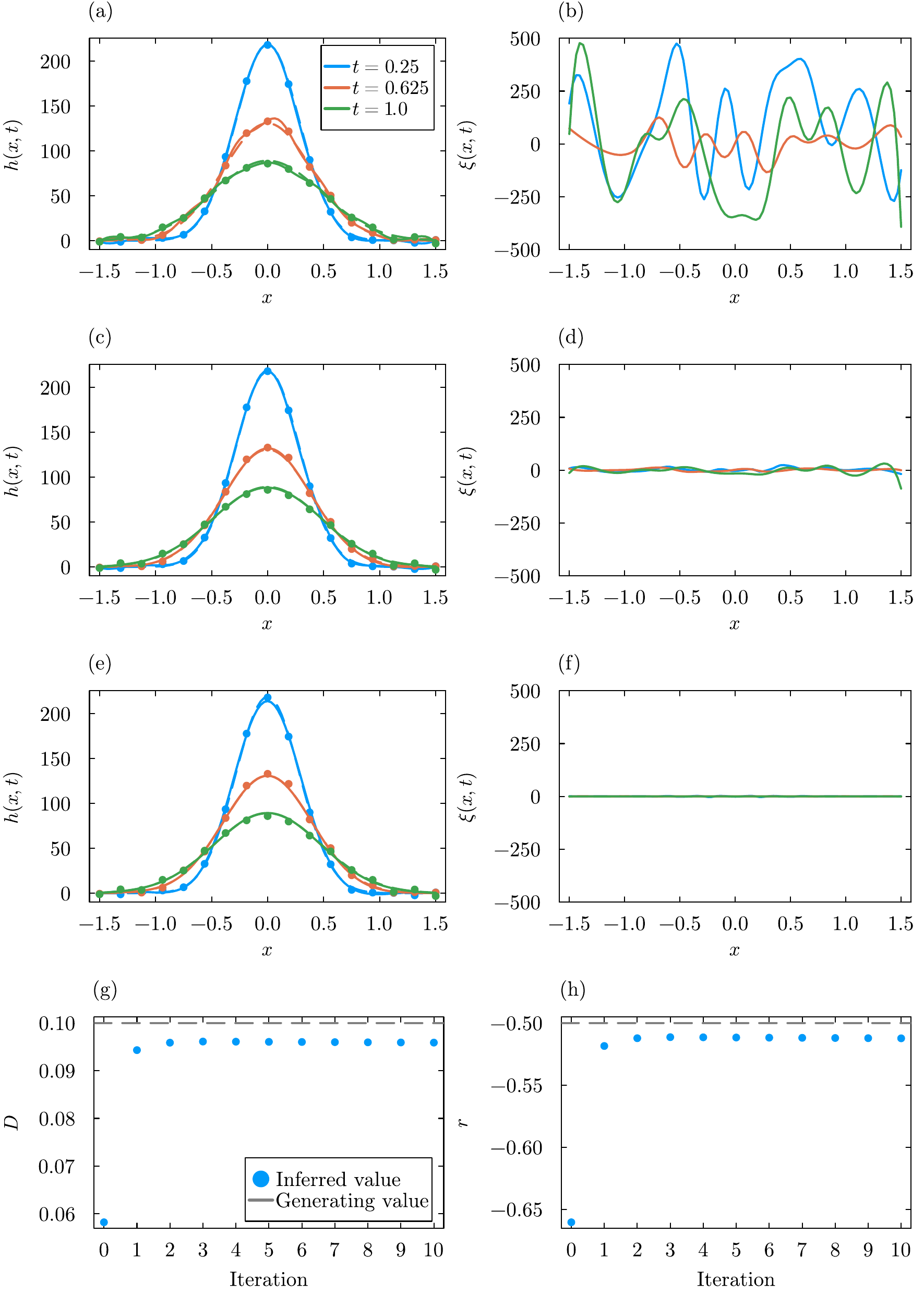}
\caption{Generalised profiling for the linear reaction-diffusion 
    equation with additive Gaussian noise.
    Circles denote observations, dashed lines denote the exact solution 
    and solid lines denote the spline approximation.
    Spline approximations and corresponding PDE residuals are shown 
    at iterations zero (a)--(b), one (c)--(d) and five (e)--(f).
    (g)--(h) Convergence of the diffusion coefficient and reaction 
    rate estimates towards the values used to generate the data.}
    \label{fig:LinearReactionDiffusionResults}
                \end{minipage}
            \end{adjustbox}
        };
    \end{tikzpicture}
\end{figure}

\Figref{fig:LinearReactionDiffusionResults} illustrates the convergence of generalised profiling for the linear 
reaction-diffusion equation. As in \Secref{sec:results_linear_advection_pde}, the initial spline 
approximation closely fits the observed data but poorly satisfies  the PDE model. After a single iteration, the PDE residual is substantially reduced 
and both parameter estimates improve. After five iterations, the parameter vector has converged and the spline closely approximates the exact solution.
We do not expect to recover the parameters exactly since we  observe only a finite number of noisy data points.
Importantly, we estimate $\boldsymbol{\theta}$ without solving  the PDE model.

Previous applications of generalised profiling have largely focused on additive Gaussian observation noise~\cite{cao_parameter_2007, cao_estimating_2008, ramsay_dynamic_2017,heckman_penalized_2000,simpson_penalized_2026,xin_qi_asymptotic_2010,xun_parameter_2013,ramsay_parameter_2007,frasso_parameter_2016}.
However, many applications involve observations that are constrained to be positive, bounded or integer-valued, for which Gaussian 
observation models may be inappropriate. We now demonstrate how generalised profiling can be extended to 
accommodate non-Gaussian observation noise.

\subsection{Linear reaction-diffusion equation with lognormal noise}
\label{sec:reaction_diffusion_lognormal}

Reaction-diffusion equations are often used to model positive quantities such as concentrations and population densities.
Additive Gaussian observation models assign a non-zero probability to negative observations, which may be inappropriate in these applications.
Here, we revisit the linear reaction-diffusion equation in \Secref{sec:LinearReactionDiffusion} using a lognormal observation model.
In addition to ensuring that observations are positive, the lognormal observation model implies that the standard deviation of the observation noise is proportional to the mean, so that noise fluctuations vanish as $h(x,t) \to 0$.

We generate $N$ independent noisy observations according to,
\begin{equation}
    d_n \sim \operatorname{Lognormal}\left(\log_\textrm{e} h(x_n,t_n) - \frac{\sigma^2}{2},\sigma^2\right),
    \qquad n=1,2,\ldots,N,
    \label{eq:lognormal_observations}
\end{equation}
where $h(x,t)$ satisfies \Eqref{eq:linear_reaction_diffusion} and 
$\sigma^2$ is the variance of the observations on the logarithmic scale.
With this parameterisation, the mean and variance of each observation are,
\begin{equation}
    \mathbb E[d_n] = h(x_n,t_n),
    \qquad
    \operatorname{Var}[d_n] = h(x_n,t_n)^2\left(\exp(\sigma^2)-1\right).
\end{equation}
In contrast to the previous examples, the observations are strictly 
positive.

Rather than approximating $h(x,t)$ directly using a tensor-product spline 
and constraining the spline to be positive, we introduce the transformation,
\begin{equation}
    \eta(x,t) = \log_{\textrm{e}} h(x,t) - \frac{\sigma^2}{2},
    \label{eq:lognormal_transformation}
\end{equation}
where $\eta(x,t)\in \mathbb R$ is unconstrained.
For constant $\sigma$, applying this transformation to 
\Eqref{eq:linear_reaction_diffusion} gives,
\begin{equation}
    \frac{\partial \eta}{\partial t} = D\left(\frac{\partial^2 \eta}{\partial x^2} + \left(\frac{\partial \eta}{\partial x}\right)^2\right) + r.
    \label{eq:lognormal_transformed_pde}
\end{equation}
Importantly, the transformation converts the lognormal observation model 
into an additive Gaussian observation model,
\begin{equation}
    \log_\textrm{e} d_n \sim \mathcal N(\eta(x_n,t_n),\sigma^2),
\end{equation}
at the expense of introducing a nonlinearity into the PDE model.
We approximate $\eta(x,t)$ using a tensor-product spline,
\begin{equation}
    \eta(x,t) = \bchi(x,t)^\T \vec h,
    \label{eq:tensor_product_spline_nonlinear}
\end{equation}
so that the data-matching objective function is,
\begin{equation}
    \ell_\textrm{d}(\vec h) = \|\;\log_{\textrm{e}} \vec d - \boldsymbol X \vec h\;\|^2,
    \label{eq:lognormal_data_matching}
\end{equation}
where the logarithm is applied elementwise to $\vec d$.
The corresponding approximation of $h(x,t)$ is strictly positive by 
construction.

As in \Secref{sec:LinearReactionDiffusion}, we seek to estimate the 
parameter vector $\boldsymbol{\theta} = [D,r]^\T$.
The pointwise PDE residual is,
\begin{equation}
\xi(\vec h,\boldsymbol{\theta},x,t) = \frac{\partial \bchi(x,t)^\T}{\partial t} \vec h - D \left(\frac{\partial^2 \bchi(x,t)^\T}{\partial x^2}\vec h + \left(\frac{\partial \bchi(x,t)^\T}{\partial x} \vec h\right)^2\right) -r.
\label{eq:lognormal_diffusion_discrepancy}
\end{equation}
Using the derivative matrices introduced in 
\Secref{sec:results_linear_advection_pde} and 
\Secref{sec:LinearReactionDiffusion}, we express the vector of PDE 
residuals evaluated at the quadrature points as,
\begin{equation}
    \boldsymbol{\xi}(\vec h,\boldsymbol{\theta}) = \boldsymbol X_t\vec h - D\left(\boldsymbol X_{xx}\vec h + (\boldsymbol X_x\vec h)^{\odot 2}\right) - r\vec 1_G,
    \label{eq:lognormal_residual_vector}
\end{equation}
where the superscript $\odot 2$ denotes element-wise squaring and $\vec 1_G$ is a vector 
of ones of length $G$.
Following the quadrature approach described in 
\Secref{sec:results_linear_advection_pde}, the model-matching objective 
function is,
\begin{equation}
    \ell_\textrm{m}(\vec h,\boldsymbol{\theta}) = \left\|\; \boldsymbol Q^{1/2}\boldsymbol{\xi}(\vec h,\boldsymbol{\theta})\;\right\|^2,
    \label{eq:lognormal_model_matching}
\end{equation}
giving the penalised objective function,
\begin{equation}
    \ell(\vec h,\boldsymbol{\theta}) = w_\textrm{d}\|\;\log_{\textrm{e}} \vec d - \boldsymbol X \vec h\;\|^2 + w_\textrm{m}\left\|\; \boldsymbol Q^{1/2}\boldsymbol{\xi}(\vec h,\boldsymbol{\theta})\;\right\|^2.
    \label{eq:lognormal_penalised_objective}
\end{equation}

Following the initialisation procedure in \Secref{sec:generalised_profiling}, we alternate between updating 
the parameter vector and spline coefficients. Although \Eqref{eq:lognormal_transformed_pde} is nonlinear in $\eta(x,t)$, 
it remains linear in $\boldsymbol{\theta}$. Consequently, as in \Secref{sec:LinearReactionDiffusion}, we update 
the parameter vector by solving the following linear system,
\begin{equation}
    \boldsymbol Q^{1/2}
    \begin{bmatrix}
        \boldsymbol X_{xx}\vec h^{*(i)} + (\boldsymbol X_x\vec h^{*(i)})^{\odot 2}
        & \vec 1_G
    \end{bmatrix}
    \boldsymbol{\theta}^{*(i+1)} =
    \boldsymbol Q^{1/2}\boldsymbol X_t\vec h^{*(i)}.
    \label{eq:lognormal_parameters}
\end{equation}
The coefficient matrix is of size $G\times 2$.

In contrast to the previous examples, updating the spline coefficients involves solving a nonlinear least-squares problem.
For fixed $\boldsymbol{\theta}=\boldsymbol{\theta}^{*(i+1)}$, we use a Gauss--Newton algorithm to update the spline coefficients.
Let $\vec h_k$ denote the $k$-th Gauss--Newton iterate, with $\vec h_0=\vec h^{*(i)}$.
We seek an updated estimate $\vec h_{k+1}=\vec h_k+\Delta\vec h$ by linearising the vector of PDE residuals,
\begin{equation}
    \boldsymbol{\xi}(\vec h_k+\Delta\vec h,\boldsymbol{\theta}) =
    \boldsymbol{\xi}(\vec h_k,\boldsymbol{\theta}) +
    \boldsymbol J(\vec h_k,\boldsymbol{\theta})\Delta\vec h +
    \mathcal O(\|\Delta\vec h\|^2),
    \label{eq:lognormal_linearisation}
\end{equation}
where $\boldsymbol J(\vec h,\boldsymbol{\theta})$ is the Jacobian 
of $\boldsymbol{\xi}(\vec h,\boldsymbol{\theta})$ with respect to 
$\vec h$.
Differentiating \Eqref{eq:lognormal_residual_vector} gives,
\begin{equation}
    \boldsymbol J(\vec h,\boldsymbol{\theta}) =
    \boldsymbol X_t - D\boldsymbol X_{xx} -
    2D\operatorname{diag}(\boldsymbol X_x\vec h)\boldsymbol X_x,
    \label{eq:lognormal_jacobian}
\end{equation}
which is of size $G\times IJ$.

Substituting the linearised residual into \Eqref{eq:lognormal_penalised_objective}, we obtain an approximation of the penalised objective function that is quadratic in $\Delta\vec h$.
We therefore update the spline coefficients by solving the stacked linear system,
\begin{equation}
    \begin{bmatrix}
        \sqrt{w_\textrm{d}} \boldsymbol X \\[4pt]
        \sqrt{w_\textrm{m}} \boldsymbol Q^{1/2}\boldsymbol J(\vec h_k,\boldsymbol{\theta})
    \end{bmatrix}
    \Delta\vec h =
    \begin{bmatrix}
        \sqrt{w_\textrm{d}}\left(\log_\textrm{e} \vec d - \boldsymbol X\vec h_k\right) \\[4pt]
        -\sqrt{w_\textrm{m}}\boldsymbol Q^{1/2}\boldsymbol{\xi}(\vec h_k,\boldsymbol{\theta})
    \end{bmatrix},
    \label{eq:lognormal_spline_update}
\end{equation}
where the stacked coefficient matrix is of size $(N+G)\times IJ$.
In \Eqref{eq:lognormal_spline_update} we solve for an increment, $\Delta\vec h$, 
rather than directly solving for the updated spline coefficients.
By repeatedly solving \Eqref{eq:lognormal_spline_update} and updating
$\vec h_{k+1}=\vec h_k+\Delta\vec h$ until convergence we can obtain the required solution $\vec h^{*(i+1)}$.

\begin{figure}[p]
    \thisfloatpagestyle{empty}
    \centering
    \rule{0pt}{0.99\textheight}%
    \begin{tikzpicture}[remember picture,overlay]
        \node[inner sep=0pt] at (current page.center) {%
            \begin{adjustbox}{max totalheight=0.96\paperheight}
                \begin{minipage}{0.9\paperwidth}
                    \centering
                    \includegraphics[width=\linewidth]{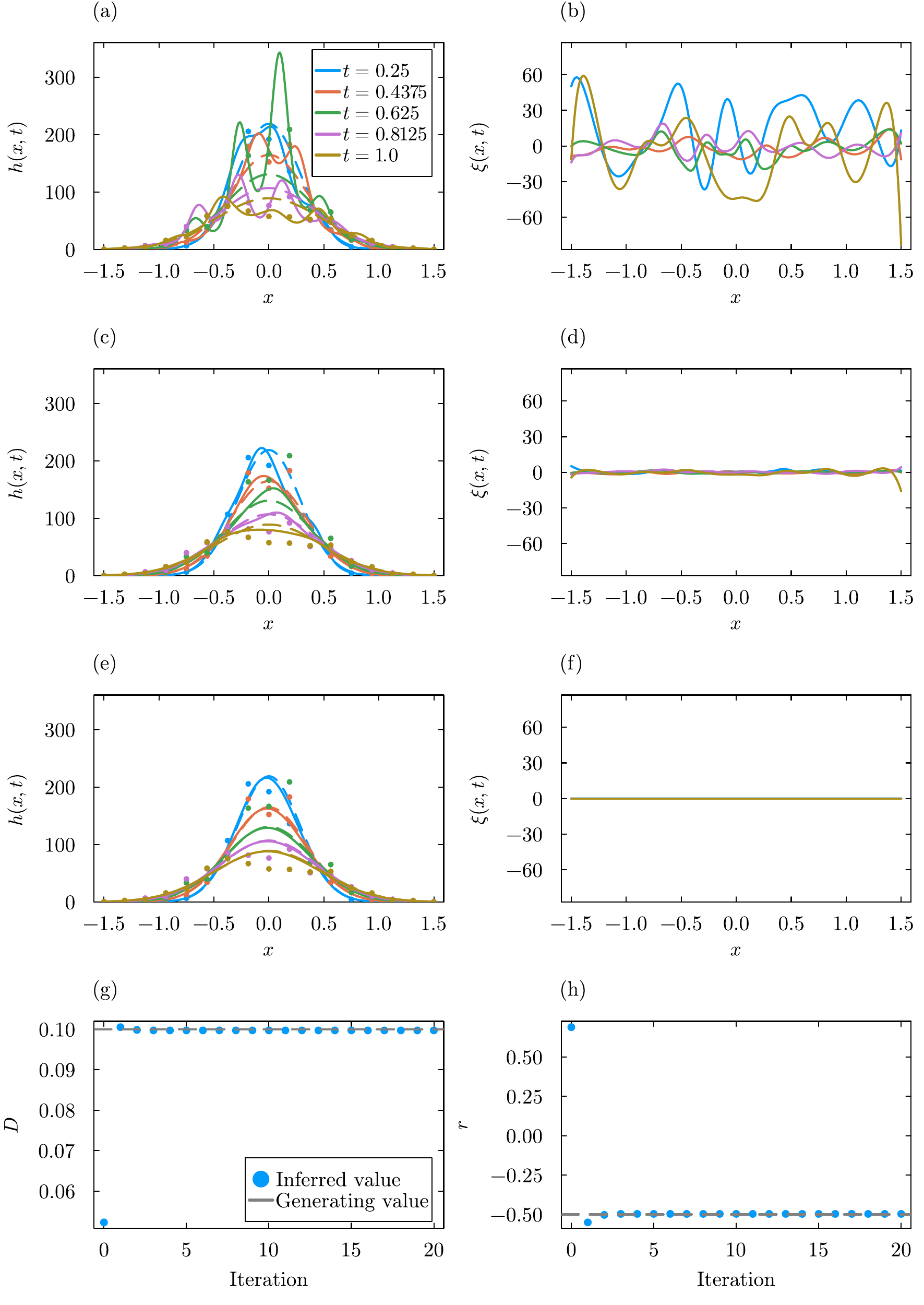}
    \caption{Generalised profiling for the linear reaction-diffusion 
    equation with lognormal noise.
    Circles denote observations, dashed lines denote the exact solution 
    and solid lines denote the spline approximation.
    Spline approximations and corresponding PDE residuals are shown 
    at iterations zero (a)--(b), one (c)--(d) and twenty (e)--(f).
    (g)--(h) Convergence of the diffusion coefficient and reaction rate estimate towards 
    the value used to generate the data.}
    \label{fig:lognormal_results}
                \end{minipage}
            \end{adjustbox}
        };
    \end{tikzpicture}
\end{figure}

\Figref{fig:lognormal_results} demonstrates the application of generalised profiling to the reaction-diffusion equation with lognormal noise.
The initial spline approximation (\Figref{fig:lognormal_results}(a)) matches the data but dramatically oscillates and fails to satisfy the PDE model (\Figref{fig:lognormal_results}(b)).
We note that the Tikhonov regularisation may improve stability of the initial estimate and reduce oscillations.
The application of a single generalised profiling iteration greatly improves the ability of the spline to satisfy the PDE model (\Figref{fig:lognormal_results}(c)--(d)).
At our final iteration we see excellent agreement between the PDE model and the spline approximation (\Figref{fig:lognormal_results}(e)--(f)). 
We note that the transformation of the PDE model has ensured that spline approximation is non-negative (\Figref{fig:lognormal_results}(a),(c),(e)).
Corresponding to the improved spline approximation, we observe that the estimates for $D$ and $r$ approach the generating value (\Figref{fig:lognormal_results}(g)--(h)).
Interestingly, convergence is non-monotonic, but this is attributed to the extremely poor initial spline approximation. 
Once we start penalising the spline approximation towards the model we see monotonic convergence. 
This example illustrates how generalised profiling can accommodate 
non-Gaussian observation noise and nonlinear PDEs while retaining 
the computational advantages of linear least-squares methods.
Both the parameter update and the nonlinear spline update involve 
solving linear least-squares problems, without solving the 
underlying PDE model.

\subsection{Fisher-Kolmogorov model with binomial noise}
\label{sec:fisher_kpp_binomial}

PDE models of biological population dispersal have been used to study various applications in ecology and cell biology, such as understanding the spread of invasive species~\cite{skellam_random_1951} and cell migration~\cite{maini_traveling_2004,crossley_modelling_2025}.
Most PDE models of population dispersal involve a diffusive term which models unbiased motility of individuals within the population, and a source term which models a birth-death process~\cite{murray_mathematical_2002}.  In particular, PDE models of cell populations describe the spatial evolution of a continuous cell density $h(x,t)$, and one of the tasks in using such a model is to relate this continuous density profile to experimental observations consisting of discrete cell counts~\cite{simpson_modelling_2024}.
In our final example, we consider a PDE process model with a binomial observation model, assuming that each sampling region can accommodate at most $K$ cells.
The expected number of cells in a sampling region at position $x$ and time $t$, denoted by $h(x,t)$, is governed by the Fisher--KPP equation~\cite{fisher_wave_1937,kolmogorov_study_nodate},
\begin{equation}
    \frac{\partial h}{\partial t}
    = D\frac{\partial^2 h}{\partial x^2}
    + rh\left(1-\frac{h}{K}\right),
    \label{eq:fkpp}
\end{equation}
where $D$ is the diffusion coefficient, $r$ is the proliferation rate and $K$ is the carrying capacity.  

We generate simulated observations according to
\begin{equation}
    d_n\sim\operatorname{Binomial}\!\left(K,\frac{h(x_n,t_n)}{K}\right),
    \qquad n=1,2,\ldots,N,
    \label{eq:fkpp_observations}
\end{equation}
where we solve~\eqref{eq:fkpp} numerically~\cite{simpson_fisherkpp-type_2024} with $D=0.1$, $r=0.25$ and $K=500$, subject to the initial condition
\begin{equation}
    h(x,0)=A\exp\left(-\frac{(x-B)^2}{l^2}\right),
    \label{eq:fkpp_initial}
\end{equation}
where $A$, $B$ and $l$ determine the amplitude, location and characteristic width of the initial cell distribution, respectively.
The binomial observation model has mean $h(x_n,t_n)$ and variance
$h(x_n,t_n)(1-h(x_n,t_n)/K)$, so that the magnitude of the observation noise depends on the underlying cell population,
vanishing as $h \to 0$ and $h \to K$.

We seek to estimate the unknown parameters, $D$, $r$ and $K$ from the observed count data $\vec d$.  The unknown parameter $K$ is an integer and requires special consideration.  For now we focus on using generalised profiling to obtain estimates for the unknown parameters, $\boldsymbol \theta = [D, r]$, and treat $K$ as known. Later in this section we demonstrate how to determine $K$ from an outer optimisation.

Following \Secref{sec:reaction_diffusion_lognormal}, we transform the governing PDE model into an unconstrained independent variable. 
For the initial condition specified in \eqref{eq:fkpp_initial}, the solution of the Fisher-KPP model has $h(x,t) \in (0,K)$, which prompts the use of the scaled logistic transformation,
\begin{equation}
    h(x,t)=\frac{K}{1+\exp(-\eta(x,t))},
    \label{eq:fkpp_logit}
\end{equation}
where $\eta(x,t)\in \mathbb R$ is unconstrained.
We note that \Eqref{eq:fkpp_logit} is a canonical choice but is not unique and different sigmoid functions can be used.

The observation noise model for our data is no longer additive or multiplicative Gaussian noise, therefore, we use a log-likelihood function as the data-matching objective function. 
By using the tensor-product spline approximation on our unconstrained variable, \Eqref{eq:tensor_product_spline_nonlinear}, the data-matching objective function for a binomial observation noise model is given by,
\begin{equation}
    \ell_\textrm{d}(\boldsymbol{h};K)
    =-\sum_{n=1}^{N}\left(
        \log_\textrm{e}\binom{K}{d_n}+d_n\bchi(x_n,t_n)^\T \vec h-K\log_\textrm{e}(1+\exp(\bchi(x_n,t_n)^\T \vec h))
    \right).
    \label{eq:fkpp_data}
\end{equation}

As with all examples in \Secref{sec:generalised_profiling}, we use the governing PDE model to define a pointwise PDE residual,
\begin{equation}
\xi(\boldsymbol{h},\boldsymbol{\theta},x,t)
    = \frac{\partial h}{\partial t}
    - D\frac{\partial^2 h}{\partial x^2}
    - rh\left(1-\frac{h}{K}\right),
    \label{eq:fkpp_pointwise}
\end{equation}
where for algebraic simplicity we write the residual in terms of $h(x,t)$ instead of $\eta(x,t)$. To determine our model-matching objective we approximate the integral of the squared PDE residual over the observation domain, $0\leq x\leq 60$ and $0\leq t\leq 40$, using the same Gauss--Legendre quadrature procedure initially outlined in \secref{sec:results_linear_advection_pde}.
We note that the logistic transformation introduces
non-polynomial terms into the integrand and, consequently,
Gauss-Legendre quadrature is no longer exact.
The vector of PDE residuals evaluated at the Gauss quadrature points is,
\begin{equation}
   \boldsymbol{\xi}(\boldsymbol{h},\boldsymbol{\theta})
    =  \boldsymbol S(\boldsymbol u)\left(\boldsymbol{X}_t\boldsymbol{h}-D            (\boldsymbol{X}_{xx}\boldsymbol{h}
            + \boldsymbol B(\boldsymbol u)
            (\boldsymbol{X}_x\boldsymbol{h})^{\odot 2}) -r\right),
    \label{eq:fkpp_residual}
\end{equation}
where,
\begin{equation}
    \boldsymbol S(\boldsymbol u) = \operatorname{diag}(\boldsymbol{u}\odot(\boldsymbol{1}_G-\boldsymbol{u})),\qquad
    \boldsymbol B(\boldsymbol u) = \operatorname{diag}(\boldsymbol{1}_G-2\boldsymbol{u}),\nonumber
\end{equation}
are diagonal matrices of size $G\times G$,
\begin{equation}
     \boldsymbol{u}
    =\boldsymbol{1}_G \oslash\left(\boldsymbol{1}_G+\exp(-\boldsymbol{X}_0\boldsymbol{h})\right),\nonumber
\end{equation}
is a vector of size $G$ and $\oslash$ denotes element-wise division.
Since $K$ is a common factor in the PDE residual following
the logistic transformation, we absorb the corresponding scaling into $w_{\textrm{m}}$. 
Finally, we have 
\begin{equation}
    \ell(\boldsymbol{h},\boldsymbol{\theta};K)
    =w_\textrm{d}\ell_\textrm{d}(\boldsymbol{h};K)
    +w_\textrm{m}\left\|\boldsymbol{Q}^{1/2}
    \boldsymbol{\xi}(\boldsymbol{h},\boldsymbol{\theta})\right\|^2,
    \label{eq:fkpp_objective}
\end{equation}
where for fixed weights, $K$ appears only in the data-matching objective function.

We obtain our initial spline approximation, $\vec h^{*(0)}$, by minimising $\ell_\textrm{d}(\boldsymbol{h};K)+\lambda\|\boldsymbol{h}\|^2$ with $\lambda=0.01$.
We then proceed with alternating solves for the parameter vector, $\boldsymbol{\theta}^{*(i+1)} = [D^{*(i+1)},r^{*(i+1)}]^\T$ and spline approximation, $\vec h^{*(i+1)}$.
Although the Fisher--KPP equation is nonlinear in $h(x,t)$, for fixed $K$ the PDE is linear in $\boldsymbol \theta$.
As such, $\boldsymbol{\theta}^{*(i+1)}$, by solving the overdetermined linear system,
\begin{equation}
    \boldsymbol{Q}^{1/2}\boldsymbol S(\boldsymbol u)
    \begin{bmatrix}
    \boldsymbol{X}_{xx}\boldsymbol{h}^{*(i)} +\boldsymbol B(\boldsymbol u)(\boldsymbol{X}_x\boldsymbol{h}^{*(i)})^{\odot 2} & 1
    \end{bmatrix}
    \boldsymbol{\theta}^{*(i+1)}
    =\boldsymbol{Q}^{1/2}\boldsymbol S(\boldsymbol u)\boldsymbol{X}_t\boldsymbol{h}^{*(i)},
    \label{eq:fkpp_parameters}
\end{equation}
where the superscript $*(i)$ denotes the $i$-th estimate and the coefficient matrix is of size $G\times 2$.

In each of the previous three examples, the data-matching objective function is quadratic in the spline coefficients. The binomial observation model introduces a non-quadratic data term. Since the binomial distribution belongs to the exponential family of distributions, we can readily construct a quadratic approximation to the data-matching objective function and use iteratively reweighted least squares (IRLS)~\cite{nelder_generalized_1972,green_iteratively_1984,dunn_generalized_2018}. Combining this approximation with a Gauss–Newton linearisation of the PDE residuals allows us to update the spline coefficients by solving a single linear least-squares problem at each iteration.

We hold $\boldsymbol{\theta}=\boldsymbol{\theta}^{*(i+1)}$ fixed and
use the previous estimate of the spline coefficients as our starting
point, $\boldsymbol{h}_0=\boldsymbol{h}^{*(i)}$.
For independent observations from a one-parameter exponential family distribution with the canonical link \cite{dunn_generalized_2018}, the second-order Taylor expansion around the current iterate $\boldsymbol{h}_k$ can be expressed as,
\begin{equation}
        \ell_\textrm{d}(\vec h; K) = \frac{1}{2}\left\|\;\boldsymbol{W}_k^{1/2}\boldsymbol{X}\Delta\boldsymbol{h}
        -\boldsymbol{W}_k^{-1/2}(\boldsymbol{d}-\boldsymbol{\mu}_k)
        \;\right\|^2 +C_k+\mathcal{O}(\|\Delta\boldsymbol{h}\|^3),
    \label{eq:fkpp_taylor}
\end{equation}
where $\vec \mu_k$ is a vector of size $N$ containing the current estimate for the mean, $\boldsymbol{W}_k$ is a diagonal matrix of size $N\times N$ containing the variances and $C_k$ collects all terms independent of $\Delta\boldsymbol{h}$.
The matrix $\boldsymbol{W}_k$ is diagonal because the observations
are independent.

As in \secref{sec:reaction_diffusion_lognormal}, we use Gauss-Newton iteration to linearise
the vector of PDE residuals.
Writing $\boldsymbol{J}_k=\boldsymbol{J}(\boldsymbol{h}_k,\boldsymbol{\theta})$
and $\boldsymbol{\xi}_k=\boldsymbol{\xi}(\boldsymbol{h}_k,\boldsymbol{\theta})$,
we combine the linearised residual
$\boldsymbol{\xi}_k+\boldsymbol{J}_k\Delta\boldsymbol{h}$ with the
weighted least-squares approximation in~\eqref{eq:fkpp_taylor}
to obtain the stacked linear system
\begin{equation}
    \begin{bmatrix}
        \sqrt{w_\textrm{d}}\,\boldsymbol{W}_k^{1/2}\boldsymbol{X}\\[3pt]
        \sqrt{w_\textrm{m}}\,\boldsymbol{Q}^{1/2}\boldsymbol{J}_k
    \end{bmatrix}
    \Delta\boldsymbol{h}
    =
    \begin{bmatrix}
        \sqrt{w_\textrm{d}}\,\boldsymbol{W}_k^{-1/2}
        \left(\boldsymbol{d}-\boldsymbol{\mu}_k\right)\\
        -\sqrt{w_\textrm{m}}\,\boldsymbol{Q}^{1/2}\boldsymbol{\xi}_k
    \end{bmatrix},
    \label{eq:fkpp_stacked}
\end{equation}
where the stacked coefficient matrix is of size $(N+G)\times IJ$.
We solve~\eqref{eq:fkpp_stacked} using least-squares and update $\boldsymbol{h}_{k+1}=\boldsymbol{h}_k+\Delta\boldsymbol{h}$.
We repeat this procedure, recalculating the binomial probabilities, weights and Jacobian at each step, until convergence to obtain $\boldsymbol{h}^{*(i+1)}$.
In practice, we bound the diagonal entries of $\boldsymbol{W}_k$ below by $10^{-8}$ to avoid division by very small numbers.

\begin{figure}[p]
    \thisfloatpagestyle{empty}
    \centering
    \rule{0pt}{0.99\textheight}%
    \begin{tikzpicture}[remember picture,overlay]
        \node[inner sep=0pt] at (current page.center) {%
            \begin{adjustbox}{max totalheight=0.96\paperheight}
                \begin{minipage}{0.9\paperwidth}
                    \centering
                    \includegraphics[width=\linewidth]{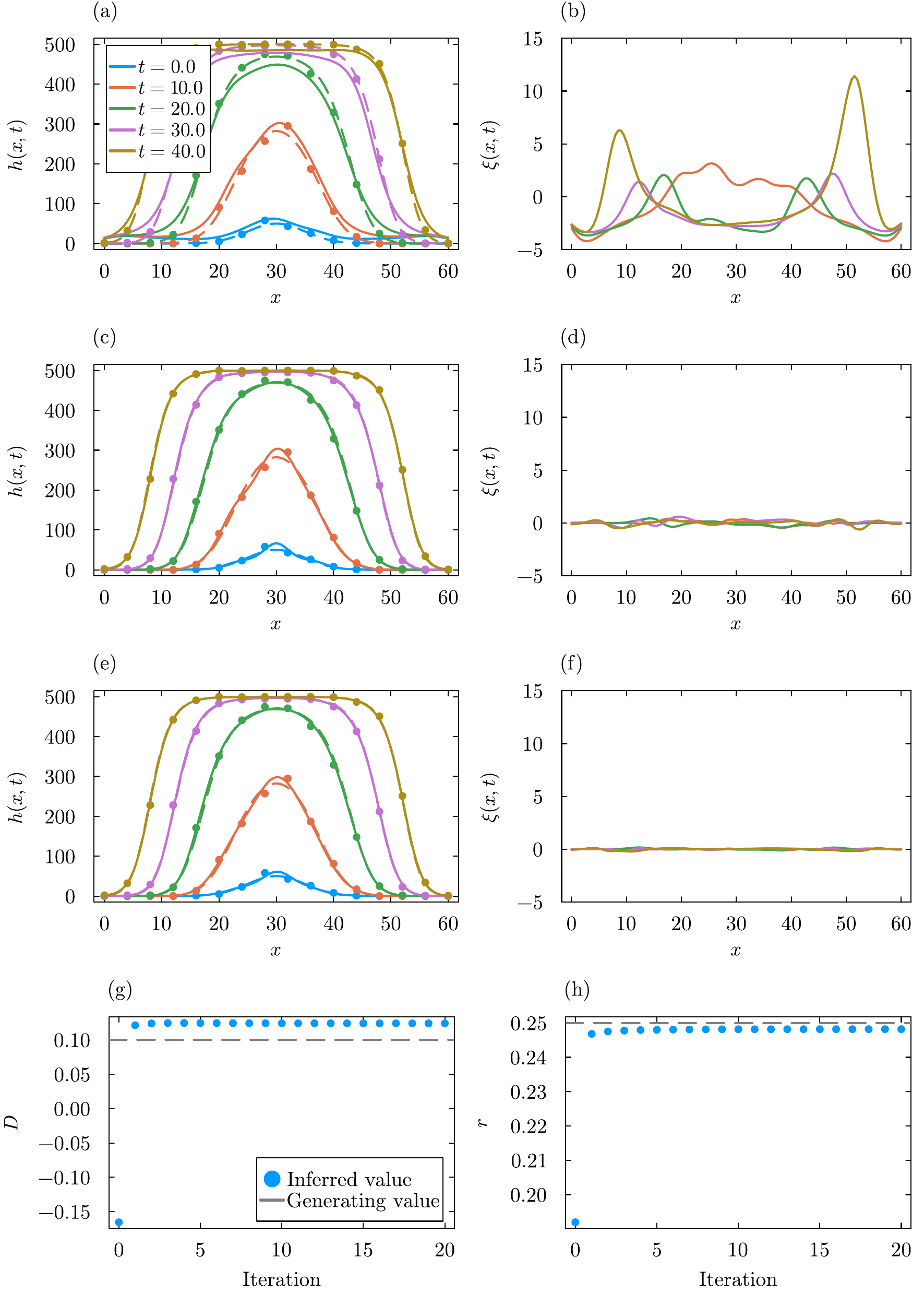}
    \caption{Generalised Profiling applied to the Fisher-KPP equation with binomial noise where $K=500$. In each panel, circles represent the observed data points, dashed lines indicate the exact solution and solid lines show the B-spline approximation. (a) The B-Spline approximation prior to any smoothing with the corresponding $\xi(x,t)$ shown in (b). (c) The B-spline approximation after a single smoothing iteration with $\xi(x,t)$ shown in (d). (e) The B-spline approximation after 5 iterations of smoothing with $\xi(x,t)$ shown in (f). (g)--(h) Comparison of the inferred diffusion coefficient and reaction term at each iteration to their true value.}
    \label{fig:example_4_results}
                \end{minipage}
            \end{adjustbox}
        };
    \end{tikzpicture}
\end{figure}

\Figref{fig:example_4_results} illustrates the convergence of generalised profiling for $K=500$.
The initial spline captures the spread of the population and the approach to carrying capacity near $x=30$ (\Figref{fig:example_4_results}(a)), with a large PDE residual near the two advancing fronts and a negative initial estimate of $D$ (\Figref{fig:example_4_results}(b),(g)). This estimate is non-physical since diffusivity is positive by definition and the Fisher-KPP model is ill-posed with $D < 0$.   Since generalised profiling does not require the solution of the PDE, our algorithm proceeds unaffected.     If required, positivity of $D$ could be enforced through a suitable parameter transformation~\cite{simpson_quantifying_2026}. 
After further iterations, the PDE residual is substantially reduced and the estimate of $D$ is positive (\Figref{fig:example_4_results}(c)--(d),(g)). The spline closely approximates both advancing fronts and the residual is small at each of the times shown in the final iteration (\Figref{fig:example_4_results}(e)--(f)).
Corresponding to the small residual, we observe that the parameter estimate for both $D$ and $r$ has stabilised close to the generating value (\Figref{fig:example_4_results}(g)--(h)).

\begin{figure}
    \centering
    \includegraphics[width=0.5\linewidth]{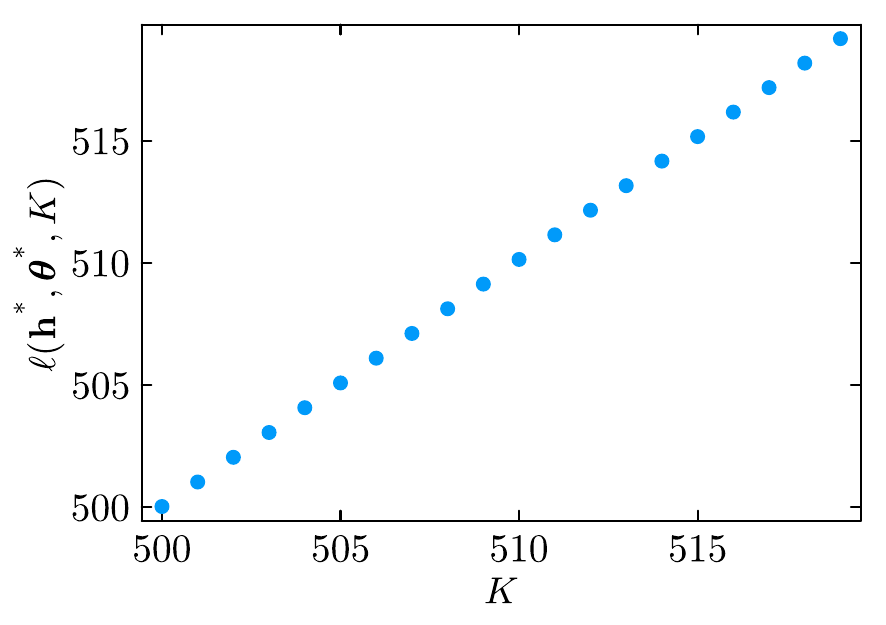}
    \linespread{0.9}\selectfont
    \caption{The value of the penalised log-likelihood for varying carrying capacity.}
    \label{fig:example_4_likelihoodK}
\end{figure}

Finally, we relax the assumption that the carrying capacity is known.
Since $K$ is the number of trials in the binomial observation model, the smallest admissible value is $K_{\min}=\max_{1\leq n\leq N}d_n$.
For each integer $K=500,501,\ldots,519$, we repeat the generalised profiling procedure and evaluate $\ell(\vec h^*,\boldsymbol \theta^*,K)$.
\Figref{fig:example_4_likelihoodK} shows that the log-likelihood increases over the range of carrying capacities considered.
Consequently, $K^*=500$, which coincides with the largest observed count and the carrying capacity used to generate the data.

\section{Conclusions and future work}

In this work, we extend generalised profiling to PDE-based process models with both Gaussian and non-Gaussian observation models, drawing on the 
exponential family of distributions. This is an important advance because previous applications of generalised profiling have largely focused on ODE-based process models with additive Gaussian observation noise. A key outcome is that we demonstrate how generalised profiling can provide accurate parameter estimates without the need to solve the governing PDE. This is feature offers an important advantage over conventional approaches to parameter estimation (e.g. MLE, MCMC) which requires the generation of a  large number of repeated PDE solutions across the parameter space, and can consequently become computationally intractable.  Our approach combines Gauss--Newton iteration with IRLS~\cite{antoniou_practical_2021,bonnans_numerical_2006,dunn_generalized_2018,nelder_generalized_1972,green_iteratively_1984}. The resulting computational framework for generalised profiling is  computationally attractive, with each iteration requiring only a linear least-squares solve.  We note that there is an interesting connection between our generalised profiling methodology and generalised linear models (GLMs). The logarithmic and logit transformations introduced in \secref{sec:reaction_diffusion_lognormal} and \secref{sec:fisher_kpp_binomial}, respectively, place physically motivated constraints on $h(x,t)$, and these correspond to commonly-used link functions in the GLM literature~\cite{dunn_generalized_2018,nelder_generalized_1972,green_iteratively_1984}. The ability to accommodate linear and nonlinear PDEs and a broad range of observation models within a unified least-squares framework has broad implications.  Given the widespread use of PDEs across science and engineering, generalised profiling has the potential to transform PDE-based inference in much the same way that GLMs have transformed statistical inference.

Our results demonstrate the potential of generalised profiling for PDE models but several aspects warrant further investigation.  Our focus here has been to arrive at point estimates, and we have not addressed uncertainty in our estimates ~\cite{preston_think_2025}. In related work, we explore finite-sample behaviour of the generalised profiling estimator through bootstrapping for ODE and PDE-based process models combined with a range of additive Gaussian and non-Gaussian observation models~\cite{simpson_quantifying_2026}.   In the current work, we apply generalised profiling without prescribing initial or boundary conditions for the PDE models. This is an important advantage of generalised profiling since it does not require solving the PDE. In contrast, conventional approaches (e.g. MLE, MCMC) require repeated solutions of the PDE and hence the specification of initial and boundary conditions, which may also introduce additional unknown parameters that must also be estimated~\cite{simpson_penalized_2026}. An interesting point for future consideration would be to investigate how the choice of stopping criterion affects the accuracy of the parameter estimates, and to work with PDE models with more than two independent variables.   Future research can investigate the use of other types of splines for higher-dimensional PDEs, where the number of tensor-product basis functions increases rapidly. 
Due to the similar loss functions used in physics-informed and biologically informed neural networks~\cite{lagergren_learning_2020,raissi_physics-informed_2019,tartakovsky_physics-informed_2020}, a systematic comparison in terms of computational efficiency, parameter accuracy and data requirements would be beneficial. Given the ubiquity of PDEs throughout mathematical sciences, our extension to generalised profiling opens up many exciting opportunities for data-informed mathematical modelling.

{\it AI Disclosure}: Generative AI tools (ChatGPT and Copilot) were used to assist with algorithm
and software development, and manuscript refinement. All results, interpretations, and
conclusions were independently verified by the authors, who take full responsibility for the
manuscript and software.
{\it Data Availability}: Open-source Julia code to replicate all calculations is provided on \href{https://github.com/EamonConway/GeneralisedProfiling.jl}{GitHub} .

\printbibliography

@book{de_boor_practical_1978,
  author       = {de Boor, Carl},
  year         = {1978},
  title        = {A Practical Guide to Splines},
  volume       = {27},
  series       = {Applied Mathematical Sciences},
  address      = {New York},
  publisher    = {Springer},
  doi          = {10.1007/978-1-4612-6333-3}
}

@article{fisher_wave_1937,
  author       = {Fisher, R. A.},
  year         = {1937},
  title        = {The wave of advance of advantageous genes},
  journal      = {Annals of Eugenics},
  shortjournal = {Ann. Eugen.},
  volume       = {7},
  number       = {4},
  pages        = {355--369},
  doi          = {10.1111/j.1469-1809.1937.tb02153.x}
}

@article{frasso_parameter_2016,
  author       = {Frasso, Gianluca and Jaeger, Jonathan and Lambert, Philippe},
  year         = {2016},
  title        = {Parameter estimation and inference in dynamic systems described by linear partial differential equations},
  journal      = {AStA Advances in Statistical Analysis},
  shortjournal = {AStA Adv. Stat. Anal.},
  volume       = {100},
  number       = {3},
  pages        = {259--287},
  doi          = {10.1007/s10182-015-0257-5}
}

@book{brooks_handbook_2011,
  editor       = {Brooks, Steve and Gelman, Andrew and Jones, Galin L. and Meng, Xiao-Li},
  year         = {2011},
  title        = {Handbook of {Markov} Chain {Monte Carlo}},
  address      = {Boca Raton},
  publisher    = {Chapman \& Hall/CRC},
  doi          = {10.1201/b10905}
}

@article{hoffman_no-u-turn_2014,
  author       = {Hoffman, Matthew D. and Gelman, Andrew},
  year         = {2014},
  title        = {The {No-U-Turn} sampler: adaptively setting path lengths in {Hamiltonian Monte Carlo}},
  journal      = {Journal of Machine Learning Research},
  shortjournal = {J. Mach. Learn. Res.},
  volume       = {15},
  number       = {47},
  pages        = {1593--1623},
  url          = {https://www.jmlr.org/papers/v15/hoffman14a.html}
}

@book{stewart_transport_1962,
  author       = {Bird, R. Byron and Stewart, Warren E. and Lightfoot, Edwin N.},
  year         = {1962},
  title        = {Transport Phenomena},
  address      = {New York},
  publisher    = {John Wiley \& Sons}
}

@article{heckman_penalized_2000,
  author       = {Heckman, Nancy E. and Ramsay, James O.},
  year         = {2000},
  title        = {Penalized regression with model-based penalties},
  journal      = {Canadian Journal of Statistics},
  shortjournal = {Can. J. Stat.},
  volume       = {28},
  number       = {2},
  pages        = {241--258},
  doi          = {10.2307/3315976}
}

@article{kolmogorov_study_nodate,
  author       = {Kolmogorov, A. N. and Petrovskii, I. G. and Piskunov, N. S.},
  year         = {1937},
  title        = {A study of the diffusion equation with increase in the amount of substance, and its application to a biological problem},
  journal      = {Bulletin of Moscow University, Mathematics and Mechanics},
  shortjournal = {Moscow Univ. Math. Bull.},
  volume       = {1},
  number       = {6},
  pages        = {1--26}
}

@book{murray_mathematical_2002,
  author       = {Murray, James D.},
  year         = {2002},
  title        = {Mathematical Biology: {I}. An Introduction},
  edition      = {3},
  volume       = {17},
  series       = {Interdisciplinary Applied Mathematics},
  address      = {New York},
  publisher    = {Springer},
  doi          = {10.1007/b98868}
}

@article{nelder_generalized_1972,
  author       = {Nelder, John A. and Wedderburn, Robert W. M.},
  year         = {1972},
  title        = {Generalized linear models},
  journal      = {Journal of the Royal Statistical Society: Series A (General)},
  shortjournal = {J. R. Stat. Soc. Ser. A Gen.},
  volume       = {135},
  number       = {3},
  pages        = {370--384},
  doi          = {10.2307/2344614}
}

@misc{polanco_bsplinekitjl_2021,
  author       = {Polanco, Juan Ignacio},
  year         = {2021},
  title        = {{BSplineKit.jl}: A collection of {B}-spline tools in {Julia}},
  howpublished = {Zenodo},
  doi          = {10.5281/zenodo.5150350}
}

@book{ramsay_dynamic_2017,
  author       = {Ramsay, James and Hooker, Giles},
  year         = {2017},
  title        = {Dynamic Data Analysis: Modeling Data with Differential Equations},
  series       = {Springer Series in Statistics},
  address      = {New York},
  publisher    = {Springer},
  doi          = {10.1007/978-1-4939-7190-9}
}

@article{simpson_penalized_2026,
  title   = {Parameter estimation for differential equation models using generalized profiling: A computational tutorial},
  author  = {Simpson, Matthew J. and Bennett, James S. and Baker, Ruth E.},
  journal = {To appear, SIAM Review},
  year    = {2027},
  doi     = {10.48550/arXiv.2602.04891}
}

@article{simpson_inference_2025,
  author       = {Simpson, Matthew J. and Plank, Michael J.},
  year         = {2025},
  title        = {Inference and prediction for stochastic models of biological populations undergoing migration and proliferation},
  journal      = {Journal of the Royal Society Interface},
  shortjournal = {J. R. Soc. Interface},
  volume       = {22},
  number       = {231},
  pages        = {20250536},
  doi          = {10.1098/rsif.2025.0536}
}

@article{simpson_fisherkpp-type_2024,
  author       = {Simpson, Matthew J. and McCue, Scott W.},
  year         = {2024},
  title        = {{Fisher}--{KPP}-type models of biological invasion: open source computational tools, key concepts and analysis},
  journal      = {Proceedings of the Royal Society A: Mathematical, Physical and Engineering Sciences},
  shortjournal = {Proc. R. Soc. A},
  volume       = {480},
  number       = {2294},
  pages        = {20240186},
  doi          = {10.1098/rspa.2024.0186}
}

@article{xun_parameter_2013,
  author       = {Xun, Xiaolei and
                  Cao, Jiguo and
                  Mallick, Bani and
                  Maity, Arnab and
                  Carroll, Raymond J.},
  year         = {2013},
  title        = {Parameter estimation of partial differential equation models},
  journal      = {Journal of the American Statistical Association},
  shortjournal = {J. Am. Stat. Assoc.},
  volume       = {108},
  number       = {503},
  pages        = {1009--1020},
  doi          = {10.1080/01621459.2013.794730}
}

@article{hastings_monte_1970,
  author       = {Hastings, W. K.},
  year         = {1970},
  title        = {{Monte Carlo} sampling methods using {Markov} chains and their applications},
  journal      = {Biometrika},
  volume       = {57},
  number       = {1},
  pages        = {97--109},
  doi          = {10.1093/biomet/57.1.97}
}

@article{siekmann_mcmc_2012,
  author       = {Siekmann, Ivo and Sneyd, James and Crampin, Edmund J.},
  year         = {2012},
  title        = {{MCMC} can detect nonidentifiable models},
  journal      = {Biophysical Journal},
  shortjournal = {Biophys. J.},
  volume       = {103},
  number       = {11},
  pages        = {2275--2286},
  doi          = {10.1016/j.bpj.2012.10.024}
}

@article{murphy_implementing_2024,
  author       = {Murphy, Ryan J. and Maclaren, Oliver J. and Simpson, Matthew J.},
  year         = {2024},
  title        = {Implementing measurement error models with mechanistic mathematical models in a likelihood-based framework for estimation, identifiability analysis and prediction in the life sciences},
  journal      = {Journal of the Royal Society Interface},
  shortjournal = {J. R. Soc. Interface},
  volume       = {21},
  number       = {210},
  pages        = {20230402},
  doi          = {10.1098/rsif.2023.0402}
}

@article{simpson_parameter_2026,
  author       = {Simpson, Matthew J. and Baker, Ruth E.},
  year         = {2026},
  title        = {Parameter identifiability, parameter estimation, and model prediction for differential equation models},
  journal      = {SIAM Review},
  shortjournal = {SIAM Rev.},
  volume       = {68},
  number       = {1},
  pages        = {153--171},
  doi          = {10.1137/24M1667968}
}

@article{ramsay_parameter_2007,
  author       = {Ramsay, J. O. and Hooker, G. and Campbell, D. and Cao, J.},
  year         = {2007},
  title        = {Parameter estimation for differential equations: a generalized smoothing approach},
  journal      = {Journal of the Royal Statistical Society: Series B (Statistical Methodology)},
  shortjournal = {J. R. Stat. Soc. Ser. B Stat. Methodol.},
  volume       = {69},
  number       = {5},
  pages        = {741--796},
  doi          = {10.1111/j.1467-9868.2007.00610.x}
}

@article{cao_parameter_2007,
  author       = {Cao, Jiguo and Ramsay, James O.},
  year         = {2007},
  title        = {Parameter cascades and profiling in functional data analysis},
  journal      = {Computational Statistics},
  shortjournal = {Comput. Stat.},
  volume       = {22},
  number       = {3},
  pages        = {335--351},
  doi          = {10.1007/s00180-007-0044-1}
}

@article{cao_estimating_2008,
  author       = {Cao, Jiguo and Fussmann, Gregor F. and Ramsay, James O.},
  year         = {2008},
  title        = {Estimating a predator-prey dynamical model with the parameter cascades method},
  journal      = {Biometrics},
  volume       = {64},
  number       = {3},
  pages        = {959--967},
  doi          = {10.1111/j.1541-0420.2007.00942.x}
}

@article{xin_qi_asymptotic_2010,
  author       = {Qi, Xin and Zhao, Hongyu},
  year         = {2010},
  title        = {Asymptotic efficiency and finite-sample properties of the generalized profiling estimation of parameters in ordinary differential equations},
  journal      = {The Annals of Statistics},
  shortjournal = {Ann. Stat.},
  volume       = {38},
  number       = {1},
  pages        = {435--481},
  doi          = {10.1214/09-AOS724}
}

@article{lagergren_learning_2020,
  author       = {Lagergren, John H. and
                  Nardini, John T. and
                  Lavigne, G. Michael and
                  Rutter, Erica M. and
                  Flores, Kevin B.},
  year         = {2020},
  title        = {Learning partial differential equations for biological transport models from noisy spatio-temporal data},
  journal      = {Proceedings of the Royal Society A: Mathematical, Physical and Engineering Sciences},
  shortjournal = {Proc. R. Soc. A},
  volume       = {476},
  number       = {2234},
  pages        = {20190800},
  doi          = {10.1098/rspa.2019.0800}
}

@book{wilmott_mathematics_1995,
  author       = {Wilmott, Paul and Howison, Sam and Dewynne, Jeff},
  year         = {1995},
  title        = {The Mathematics of Financial Derivatives: A Student Introduction},
  address      = {Cambridge},
  publisher    = {Cambridge University Press},
  doi          = {10.1017/CBO9780511812545}
}

@book{misner_gravitation_2017,
  author       = {Misner, Charles W. and Thorne, Kip S. and Wheeler, John Archibald},
  year         = {2017},
  title        = {Gravitation},
  address      = {Princeton, NJ},
  publisher    = {Princeton University Press}
}

@book{bradie_friendly_2006,
  author       = {Bradie, Brian},
  year         = {2006},
  title        = {A Friendly Introduction to Numerical Analysis},
  address      = {New Delhi},
  publisher    = {Pearson Education}
}

@article{melvin_mixed_2024,
  author       = {Melvin, Thomas and
                  Shipway, Ben and
                  Wood, Nigel and
                  Benacchio, Tommaso and
                  Bendall, Thomas and
                  Boutle, Ian and
                  Brown, Alex and
                  Johnson, Christine and
                  Kent, James and
                  Pring, Stephen and
                  Smith, Chris and
                  Zerroukat, Mohamed and
                  Cotter, Colin and
                  Thuburn, John},
  year         = {2024},
  title        = {A mixed finite-element, finite-volume, semi-implicit discretisation for atmospheric dynamics: spherical geometry},
  journal      = {Quarterly Journal of the Royal Meteorological Society},
  shortjournal = {Q. J. R. Meteorol. Soc.},
  volume       = {150},
  number       = {764},
  pages        = {4252--4269},
  doi          = {10.1002/qj.4814}
}

@article{bezanson_julia_2017,
  author       = {Bezanson, Jeff and Edelman, Alan and Karpinski, Stefan and Shah, Viral B.},
  year         = {2017},
  title        = {{Julia}: a fresh approach to numerical computing},
  journal      = {SIAM Review},
  shortjournal = {SIAM Rev.},
  volume       = {59},
  number       = {1},
  pages        = {65--98},
  doi          = {10.1137/141000671}
}

@book{zill_differential_nodate,
  author       = {Zill, Dennis G. and Cullen, Michael R.},
  year         = {1997},
  title        = {Differential Equations with Boundary-Value Problems},
  edition      = {4},
  address      = {Pacific Grove, CA},
  publisher    = {Brooks/Cole}
}

@incollection{tikhonov_numerical_1995,
  author       = {Tikhonov, A. N. and Goncharsky, A. V. and Stepanov, V. V. and Yagola, A. G.},
  year         = {1995},
  title        = {Numerical methods for the approximate solution of ill-posed problems on compact sets},
  booktitle    = {Numerical Methods for the Solution of Ill-Posed Problems},
  volume       = {328},
  series       = {Mathematics and Its Applications},
  pages        = {65--79},
  address      = {Dordrecht},
  publisher    = {Springer},
  doi          = {10.1007/978-94-015-8480-7_3}
}

@article{cox_numerical_1972,
  author       = {Cox, M. G.},
  year         = {1972},
  title        = {The numerical evaluation of {B}-splines},
  journal      = {IMA Journal of Applied Mathematics},
  shortjournal = {IMA J. Appl. Math.},
  volume       = {10},
  number       = {2},
  pages        = {134--149},
  doi          = {10.1093/imamat/10.2.134}
}

@article{de_boor_calculating_1972,
  author       = {de Boor, Carl},
  year         = {1972},
  title        = {On calculating with {B}-splines},
  journal      = {Journal of Approximation Theory},
  shortjournal = {J. Approx. Theory},
  volume       = {6},
  number       = {1},
  pages        = {50--62},
  doi          = {10.1016/0021-9045(72)90080-9}
}

@book{haberman_applied_2013,
  author       = {Haberman, Richard},
  year         = {2013},
  title        = {Applied Partial Differential Equations with {Fourier} Series and Boundary Value Problems},
  edition      = {5},
  address      = {Upper Saddle River, NJ},
  publisher    = {Pearson Education}
}

@article{nanshan_dynamical_2022,
  author       = {Nanshan, Muye and Zhang, Nan and Xun, Xiaolei and Cao, Jiguo},
  year         = {2022},
  title        = {Dynamical modeling for non-{Gaussian} data with high-dimensional sparse ordinary differential equations},
  journal      = {Computational Statistics \& Data Analysis},
  shortjournal = {Comput. Stat. Data Anal.},
  volume       = {173},
  pages        = {107483},
  doi          = {10.1016/j.csda.2022.107483}
}

@article{green_iteratively_1984,
  author       = {Green, P. J.},
  year         = {1984},
  title        = {Iteratively reweighted least squares for maximum likelihood estimation, and some robust and resistant alternatives},
  journal      = {Journal of the Royal Statistical Society: Series B (Methodological)},
  shortjournal = {J. R. Stat. Soc. Ser. B Methodol.},
  volume       = {46},
  number       = {2},
  pages        = {149--170},
  doi          = {10.1111/j.2517-6161.1984.tb01288.x}
}

@book{wasserman_all_2004,
  author       = {Wasserman, Larry},
  year         = {2004},
  title        = {All of Statistics: A Concise Course in Statistical Inference},
  series       = {Springer Texts in Statistics},
  address      = {New York},
  publisher    = {Springer},
  doi          = {10.1007/978-0-387-21736-9}
}

@book{bueler_petsc_2020,
  author       = {Bueler, Ed},
  year         = {2020},
  title        = {{PETSc} for Partial Differential Equations: Numerical Solutions in {C} and {Python}},
  volume       = {31},
  series       = {Software, Environments, and Tools},
  address      = {Philadelphia, PA},
  publisher    = {Society for Industrial and Applied Mathematics},
  doi          = {10.1137/1.9781611976311}
}

@book{axler_linear_1997,
  author       = {Axler, Sheldon},
  year         = {1997},
  title        = {Linear Algebra Done Right},
  edition      = {2},
  series       = {Undergraduate Texts in Mathematics},
  address      = {New York},
  publisher    = {Springer}
}

@book{bonnans_numerical_2006,
  author       = {Bonnans, J. Fr{\'e}d{\'e}ric and
                  Gilbert, J. Charles and
                  Lemar{\'e}chal, Claude and
                  Sagastiz{\'a}bal, Claudia A.},
  year         = {2006},
  title        = {Numerical Optimization: Theoretical and Practical Aspects},
  edition      = {2},
  series       = {Universitext},
  address      = {Berlin},
  publisher    = {Springer},
  doi          = {10.1007/978-3-540-35447-5}
}

@book{antoniou_practical_2021,
  author       = {Antoniou, Andreas and Lu, Wu-Sheng},
  year         = {2021},
  title        = {Practical Optimization: Algorithms and Engineering Applications},
  edition      = {2},
  series       = {Texts in Computer Science},
  address      = {New York},
  publisher    = {Springer},
  doi          = {10.1007/978-1-0716-0843-2}
}

@book{dunn_generalized_2018,
  author       = {Dunn, Peter K. and Smyth, Gordon K.},
  year         = {2018},
  title        = {Generalized Linear Models with Examples in {R}},
  series       = {Springer Texts in Statistics},
  address      = {New York},
  publisher    = {Springer},
  doi          = {10.1007/978-1-4419-0118-7}
}

@misc{simpson_quantifying_2026,
  author       = {Simpson, Matthew J. and Conway, Eamon},
  year         = {2026},
  title        = {Quantifying parameter and predictive uncertainty with generalised profiling},
  eprinttype   = {arxiv},
  eprint       = {2612.21320},
  eprintclass  = {stat.ME}
}

@article{simpson_modelling_2024,
  author       = {Simpson, Matthew J. and Murphy, Ryan J. and Maclaren, Oliver J.},
  year         = {2024},
  title        = {Modelling count data with partial differential equation models in biology},
  journal      = {Journal of Theoretical Biology},
  shortjournal = {J. Theor. Biol.},
  volume       = {580},
  pages        = {111732},
  doi          = {10.1016/j.jtbi.2024.111732}
}

@article{tartakovsky_physics-informed_2020,
  author       = {Tartakovsky, A. M. and
                  Ortiz Marrero, C. and
                  Perdikaris, Paris and
                  Tartakovsky, G. D. and
                  Barajas-Solano, D.},
  year         = {2020},
  title        = {Physics-informed deep neural networks for learning parameters and constitutive relationships in subsurface flow problems},
  journal      = {Water Resources Research},
  shortjournal = {Water Resour. Res.},
  volume       = {56},
  number       = {5},
  pages        = {e2019WR026731},
  doi          = {10.1029/2019WR026731}
}

@article{raissi_physics-informed_2019,
  author       = {Raissi, M. and Perdikaris, P. and Karniadakis, G. E.},
  year         = {2019},
  title        = {Physics-informed neural networks: a deep learning framework for solving forward and inverse problems involving nonlinear partial differential equations},
  journal      = {Journal of Computational Physics},
  shortjournal = {J. Comput. Phys.},
  volume       = {378},
  pages        = {686--707},
  doi          = {10.1016/j.jcp.2018.10.045}
}

@book{pawitan_all_2001,
  author       = {Pawitan, Yudi},
  year         = {2001},
  title        = {In All Likelihood: Statistical Modelling and Inference Using Likelihood},
  address      = {Oxford},
  publisher    = {Oxford University Press},
  doi          = {10.1093/oso/9780198507659.001.0001}
}

@article{skellam_random_1951,
  author       = {Skellam, J. G.},
  year         = {1951},
  title        = {Random dispersal in theoretical populations},
  journal      = {Biometrika},
  volume       = {38},
  number       = {1--2},
  pages        = {196--218},
  doi          = {10.1093/biomet/38.1-2.196}
}

@article{maini_traveling_2004,
  author       = {Maini, P. K. and McElwain, D. L. S. and Leavesley, D. I.},
  year         = {2004},
  title        = {Traveling wave model to interpret a wound-healing cell migration assay for human peritoneal mesothelial cells},
  journal      = {Tissue Engineering},
  shortjournal = {Tissue Eng.},
  volume       = {10},
  number       = {3--4},
  pages        = {475--482},
  doi          = {10.1089/107632704323061834}
}

@article{breto_time_2009,
  author       = {Bret{\'o}, Carles and
                  He, Daihai and
                  Ionides, Edward L. and
                  King, Aaron A.},
  year         = {2009},
  title        = {Time series analysis via mechanistic models},
  journal      = {The Annals of Applied Statistics},
  shortjournal = {Ann. Appl. Stat.},
  volume       = {3},
  number       = {1},
  pages        = {319--348},
  doi          = {10.1214/08-AOAS201}
}

@article{wheeler_informing_2024,
  author       = {Wheeler, Jesse and
                  Rosengart, AnnaElaine and
                  Jiang, Zhuoxun and
                  Tan, Kevin and
                  Treutle, Noah and
                  Ionides, Edward L.},
  year         = {2024},
  title        = {Informing policy via dynamic models: cholera in {Haiti}},
  journal      = {PLOS Computational Biology},
  shortjournal = {PLoS Comput. Biol.},
  volume       = {20},
  number       = {4},
  pages        = {e1012032},
  doi          = {10.1371/journal.pcbi.1012032}
}

@article{abbott_estimating_2020,
  author       = {Abbott, Sam and
                  Hellewell, Joel and
                  Thompson, Robin N. and
                  Sherratt, Katharine and
                  Gibbs, Hamish P. and
                  Bosse, Nikos I. and
                  Munday, James D. and
                  Meakin, Sophie and
                  Doughty, Emma L. and
                  Chun, June Young and
                  Chan, Yung-Wai Desmond and
                  Finger, Flavio and
                  Campbell, Paul and
                  Endo, Akira and
                  Pearson, Carl A. B. and
                  Gimma, Amy and
                  Russell, Tim and
                  {CMMID COVID modelling group} and
                  Flasche, Stefan and
                  Kucharski, Adam J. and
                  Eggo, Rosalind M. and
                  Funk, Sebastian},
  year         = {2020},
  title        = {Estimating the time-varying reproduction number of {SARS-CoV-2} using national and subnational case counts},
  journal      = {Wellcome Open Research},
  shortjournal = {Wellcome Open Res.},
  volume       = {5},
  pages        = {112},
  doi          = {10.12688/wellcomeopenres.16006.2}
}

@article{golding_modelling_2023,
  author       = {Golding, Nick and
                  Price, David J. and
                  Ryan, Gerard and
                  McVernon, Jodie and
                  McCaw, James M. and
                  Shearer, Freya M.},
  year         = {2023},
  title        = {A modelling approach to estimate the transmissibility of {SARS-CoV-2} during periods of high, low, and zero case incidence},
  journal      = {eLife},
  shortjournal = {eLife},
  volume       = {12},
  pages        = {e78089},
  doi          = {10.7554/eLife.78089}
}

@article{preston_think_2025,
  author       = {Preston, Simon P. and
                  Wilkinson, Richard D. and
                  Clayton, Richard H. and
                  Chappell, Mike J. and
                  Mirams, Gary R.},
  year         = {2025},
  title        = {Think before you fit: parameter identifiability, sensitivity and uncertainty in systems biology models},
  journal      = {Current Opinion in Systems Biology},
  shortjournal = {Curr. Opin. Syst. Biol.},
  volume       = {42},
  pages        = {100563},
  doi          = {10.1016/j.coisb.2025.100563}
}

@article{crossley_modelling_2025,
  author       = {Crossley, Rebecca M. and Maini, Philip K. and Baker, Ruth E.},
  year         = {2025},
  title        = {Modelling the impact of phenotypic heterogeneity on cell migration: a continuum framework derived from individual-based principles},
  journal      = {Bulletin of Mathematical Biology},
  shortjournal = {Bull. Math. Biol.},
  volume       = {87},
  number       = {9},
  pages        = {123},
  doi          = {10.1007/s11538-025-01502-5}
}
\end{document}